\documentclass[twocolumn]{article}

\usepackage{template/paper}
\usepackage{booktabs}
\usepackage{microtype}
\usepackage{stfloats}
\usepackage{placeins}
\usepackage{algorithm}
\usepackage{algpseudocode}
\renewcommand{\PaperRunningHeader}{Preprint. Under review.}
\renewcommand{\PaperFirstPageLeftHeader}{\textit{Preprint version}}
\renewcommand{\PaperFirstPageRightHeader}{\today}
\renewcommand{\PaperSupplementTitle}{Supplemental Material}

\title{Mesoscopic Analysis for Opinion--Network Coevolution\\
  under Algorithmic Recommendation}

\author{%
  Junning Zhao$^{1}$, Kazutoshi Sasahara$^{2}$, and Yu Chen$^{1}$\par\vspace{0.5em}
  \small $^{1}$Department of Human and Engineered Environmental Studies, Graduate School of Frontier Sciences, The University of Tokyo,\\
  \small 5-1-5 Kashiwanoha, Kashiwa, Chiba 277-8563, Japan\\
  \small $^{2}$Department of Innovation Science, School of Environment and Society, Institute of Science Tokyo,\\
  \small 3-3-6 Shibaura, Minato, Tokyo 108-0023, Japan
}

\date{}

\begin{document}

\raggedbottom
\maketitle

\begin{refsection}
  \begin{abstract}
    Recommendation supplies opinion exposure and replacement targets through the same list, raising the question of how shared exposure organizes the relative dynamics of social influence and social selection.
We derive a deterministic node--edge measure map for bounded-confidence dynamics with Hegselmann--Krause averaging or Deffuant selection and weighted recommendation, using a finite-exposure closure to average opinion updates and paired edge replacement over the same finite followee and recommendation lists.
We show that for influence rate $\alpha$ and rewiring rate $q$, the leading small-update evolution depends on $r=q/\alpha$ at scaled time $\tau=\alpha t$, with recommendation, confidence, list lengths, and initial state fixed.
In the $\epsilon=0.4$ scan, strong opinion-based recommendation increases both node and edge integrated energy-relaxation times relative to random recommendation, with a larger proportional node increase and hence a lower edge-to-node relaxation-time ratio.
Matched microscopic comparisons reproduce this contrast at $r=2$. Across $N=250$--$4000$ at the same confidence and relative rate, all three recommendation rules retain differentiated opinions and preferential concordant pairing on average despite their different relative responses.
Remaining discrepancies in node relaxation times and sensitivity of terminal peak predictions to numerical representation motivate richer conditional closures and a description of terminal-state selection and its finite-system variability.

  \end{abstract}

  {\small\noindent\textbf{Keywords:} Opinion dynamics; Adaptive networks; Algorithmic recommendation; Bounded confidence; Kinetic closure.\par}
  \medskip

  \section{Introduction}\label{sec:intro}

Social influence through opinion updating and social selection through rewiring jointly shape collective opinion formation. Bounded-confidence models produce consensus or separated opinion clusters through selective interaction~\cite{deffuant2000mixing,hegselmann2002opinion}. On adaptive networks, opinions affect which connections persist, and changing connections alter subsequent influence~\cite{kozma2008consensus,sasahara2021social}. Opinion-cluster formation and network reorganization can proceed on distinct timescales, whose competition changes collective organization and convergence~\cite{kozma2008consensus,kan2023adaptive,nugent2023evolving}.

Recommendation adds algorithmic selection to this feedback. Opinion-biased partner selection can increase fragmentation and slow convergence~\cite{sirbu2019algorithmic}; structural link recommendation and local edge updates can promote polarization~\cite{santos2021link,bhalla2023local}. Analytical models also describe feedback between personalized content and opinion change~\cite{rossi2022closed}.

A recommendation close to its receiver can induce little opinion motion while remaining a valid target for connection replacement. Finite-screen models condition opinion updating and unfollowing on the messages available to a user~\cite{sasahara2021social}; here, concordant items or valid replacement targets may be absent, and opinion averaging depends on the realized concordant count. Social influence and social selection use the same exposure list in this setting, but their nominal rates do not directly specify realized opinion and network change. The remaining question is how recommendation converts these nominal rates into unequal opinion and network responses as collective organization develops.

We ask two questions:

\noindent\textbf{(RQ1)} \emph{Which conditions govern the relative dynamics of social influence and social selection under recommendation?}

\noindent\textbf{(RQ2)} \emph{How do these conditions and recommendation rules shape node and edge responses and collective organization?}

To answer them, we study a directed adaptive network with fixed out-degree and weighted stochastic recommendation. The microscopic rules draw on influence--unfollowing models~\cite{sasahara2021social} and a previous content-recommendation model~\cite{zhao2026simulation}. Each exposure carries its sender's current opinion; histories and reposting are omitted to isolate the shared-exposure mechanism.

Microscopic descriptions track individual opinions and connections; macroscopic summaries, such as opinion variance and edge concordance, describe aggregate responses. Our mesoscopic description evolves a node-opinion probability measure $\rho$ and directed-edge measure $E$, retaining opinion frequencies and opinion-conditioned pairing without tracking agent identities. We formulate their deterministic evolution through a node--edge measure map, hereafter the measure map.

Building on kinetic and adaptive-network closures~\cite{albi2017opinion,burger2022kinetic,demirel2014moment}, we develop a finite-exposure closure by specifying the joint law of followee and recommendation lists from the node and edge measures before averaging opinion updates and replacement events. This retains random concordant counts, empty-list events, and replacement eligibility. Paired edge gain and loss preserve fixed out-degree, while a synchronous mixed increment accounts for opinion motion on replaced edges.

The resulting theory connects relative-rate scaling to unequal node and edge responses. With no independent background diffusion and fixed recommendation, confidence, list lengths, and initial state, $r = q/\alpha$ controls the leading small-update evolution at $\tau = \alpha t$. At $\epsilon=0.4$, matched microscopic ensembles show that Opinion4 increases both node and edge integrated energy-relaxation times relative to Random, with a larger proportional node increase and thus a lower edge-to-node time ratio. Across the tested population sizes, opinion differentiation and preferential concordant pairing coexist with different relative node and edge responses under the three recommendation rules.

Section~\ref{sec:background} places this construction in the kinetic and adaptive-network literature; Sec.~\ref{sec:methods} defines the measure map and observables. Section~\ref{sec:results} proceeds from the shared exposure event to relative-rate scaling (Sec.~\ref{sec:parameter-scaling-results}), recommendation responses and microscopic comparisons (Secs.~\ref{sec:energy-relaxation-results}--\ref{sec:micro-response-results}), stationary separated states (Sec.~\ref{sec:stationary-separated-groups}), and population-size comparisons (Sec.~\ref{sec:population-scale-results}). Sections~\ref{sec:theory-discussion} and~\ref{sec:conclusion} discuss the implications and summarize the answers. The Supplemental Material contains derivations, estimation protocols, numerical checks, and additional results.

\section{Background}\label{sec:background}

\subsection{Bounded confidence, adaptive networks, and recommendation}

Bounded-confidence models restrict influence to opinions within a confidence radius. The classical Deffuant model represents random pairwise exchanges in which both participants compromise~\cite{deffuant2000mixing}. The Hegselmann--Krause (HK) model averages a group of acceptable opinions~\cite{hegselmann2002opinion}. Both rules can produce consensus or separated opinion clusters~\cite{castellano2009statistical}.

Adaptive opinion networks couple selective influence to changing connections: opinions affect which ties persist, and the changed network alters subsequent exposure~\cite{kozma2008consensus,sasahara2021social,nugent2023evolving}. Algorithmic partner selection can amplify fragmentation~\cite{sirbu2019algorithmic}; link recommendation and local network updates can modify opinion and connection dynamics~\cite{santos2021link,bhalla2023local}. Recommendation therefore affects both the opinions an agent encounters and the accounts available for connection replacement.

Common-neighbor and other proximity scores are established link predictors~\cite{libennowell2007link}. Such account-level scores need not be determined by aggregate opinion and edge distributions.

\subsection{Measure descriptions and kinetic closures}

Microscopic update rules specify how individual opinions and connections change. Kinetic descriptions seek evolution equations for their distributions, linking these rules to population-level responses. Probability-measure mean-field equations and nonlinear Markov descriptions retain nonlocal transition operators without requiring a smooth opinion density~\cite{como2011scaling,gomezserrano2012bounded}. Krause-type group averaging likewise admits a measure push-forward description~\cite{canuto2012eulerian}. Large-population averaging and a small-update expansion are distinct reductions: a finite-step measure equation retains nonlocal jumps, while a local Fokker--Planck approximation requires a specified small-interaction scaling~\cite{toscani2006kinetic}.

Albi et al.\ couple opinion interactions to connection formation and removal through an opinion--connectivity distribution~\cite{albi2017opinion}. Burger derives a node--edge marginal hierarchy and proposes pair closures~\cite{burger2022kinetic}. Adaptive-network moment closures retain motifs or neighborhood-count classes~\cite{demirel2014moment}; other approaches couple nonlocal PDEs to network evolution~\cite{fagioli2024opinion}. Pair resolution records opinion-conditioned connections but can miss correlations and active motifs near fragmentation~\cite{bohme2011analytical,demirel2014moment}.

Our mesoscopic state consists of a node measure $\rho$ and directed-edge measure $E$. This resolution distinguishes different opinion-conditioned connection patterns at the same node-opinion distribution. Closing its evolution requires assumptions about exposure lists and edge-conditioned transitions. The exposure lengths remain finite, so random concordant counts, conditional selection, empty concordant lists, and replacement eligibility remain in the transition law. Macroscopic summaries, including the energy observables below, are computed from the evolving measures. Closing equations for selected aggregate quantities would provide a further reduction to a macroscopic dynamical model.

\subsection{Interaction energies as observables}

Reciprocal bounded-confidence attraction has a truncated quadratic pair potential, with a gradient-flow interpretation in suitable reciprocal models~\cite{goddard2022noisy}. We use this potential to compare disagreement over population pairs and directed edges. Directed exposure and recommendation need not generate its gradient flow, so the energies serve as observables of the coupled dynamics. Section~\ref{sec:methods} constructs the measure map and its observables.

\section{Methods}\label{sec:methods}

We derive the measure map from a shared finite exposure event, specify its computation, and obtain effective rates and energy observables. Here a closure replaces information about individual neighborhoods and event correlations with assumptions based on the retained node and edge measures. Exact microscopic projections and closure details are in Supp. Sec.~\ref{sec:supp-derivations}; continuous-time and local representations are developed in Supp. Sec.~\ref{sec:supp-local-representation}.

\subsection{Microscopic state and update rules}
\label{sec:micro-kernel}

We consider a directed graph with $N$ agents, each with fixed out-degree $k_{\rm N} = \bar k > 0$. The convention $A_{ij} = 1$ means that $i$ follows $j$, and $x_i \in \Omega = [-1,1]$ is the opinion of agent $i$. The complete microscopic state is $\Xi_t = (\boldsymbol X_t,A_t)$, with $\boldsymbol X_t = (x_1(t),\ldots,x_N(t))$. We study the no-repost, no-history reduction: each exposure carries its sender's current opinion, and exposure lists and update choices are generated conditionally on $\Xi_t$. No independent background diffusion is included.

All agents update synchronously from the old state, using the same realized exposure lists for opinion updating and rewiring. Agent $i$ observes its $k_{\rm N}$ followees and a list of $k_{\rm R}$ agents supplied by recommendation algorithm $a$. Concordance at confidence radius $\epsilon$ is determined by
\begin{equation}
  H_\epsilon(x,y) := \boldsymbol1_{\{|x-y| \leq \epsilon\}}.
  \label{eq:confidence-kernel}
\end{equation}
The concordant submultiset of the exposure multiset $\mathcal L_i$ is $\mathcal C_i = \{y \in \mathcal L_i:H_\epsilon(x_i,y) = 1\}$, with repeated exposures retained. The fraction $\alpha_{\rm s} \in[0,1]$ sets the opinion update size. For a nonempty concordant list, the opinion-update rule $\chi \in \{H,D\}$ specifies HK averaging or uniform Deffuant selection:
\begin{align}
  x_i^+ & = x_i + \alpha_{\rm s} \frac{\sum_{y \in \mathcal C_i}(y - x_i)}{|\mathcal C_i|}, &  & \chi = H, \label{eq:micro-hk}       \\
  x_i^+ & = (1 - \alpha_{\rm s})x_i + \alpha_{\rm s}Y,                                      &  & \chi = D, \label{eq:micro-deffuant}
\end{align}
where $Y$ is selected uniformly over concordant exposure occurrences. An empty $\mathcal C_i$ leaves the opinion unchanged. Both rules update only the receiver; this Deffuant rule differs from the classical bilateral update. An agent is eligible for rewiring when its list contains both a discordant followee and a concordant recommendation. With acceptance probability $q_{\rm s} \in[0,1]$, it replaces a discordant followee with a concordant recommendation, choosing uniformly among the eligible occurrences of each type. Supp. Sec.~\ref{sec:supp-microscopic-step} gives the complete one-step transition kernel and its exact projections.

\subsection{Node--edge state and the measure map}
\label{sec:pair-state}

The empirical node-opinion probability measure and directed-edge measure are
\begin{align}
  \rho_N(dx,t) & = \frac1N\sum_i\delta_{x_i(t)}(dx), \label{eq:rho-empirical}                                   \\
  E_N(dx,dy,t) & = \frac1N\sum_{i,j}A_{ij}(t) \delta_{x_i(t)}(dx)\delta_{x_j(t)}(dy). \label{eq:edge-empirical}
\end{align}
Here $\delta_u$ is the Dirac probability measure at $u$, and $\langle f,M\rangle = \int f\,dM$ denotes integration against a measure. Fixed out-degree gives $\rho_N(\Omega) = 1$ and $E_N(dx,\Omega) = \bar k\rho_N(dx)$. The deterministic retained state is
\begin{equation}
  Z_t := (\rho(dx,t),E(dx,dy,t)).
  \label{eq:pair-state}
\end{equation}
We use mesoscopic for this node--edge distribution resolution, defined by the retained information rather than the population size $N$. The measures retain opinion frequencies and opinion-conditioned connections, including atomic opinion clusters, without tracking agent identities. Their evolution is closed by approximating exposure and endpoint transitions from the retained state. Energy and concordance are aggregate observables computed from these evolving measures. The normalized directed-edge distribution $e = E/\bar k$ is the probability law of the endpoints of a uniformly sampled directed edge. Its source marginal is $\rho$ and its target marginal is $\rho_{\rm in}(dy) = e(\Omega,dy)$.

Let one synchronous opportunity span the physical interval $\Delta t$, and define its frequency $\nu = \Delta t^{-1}$. The rate parameters $\alpha,q$ correspond to the microscopic fractions through
\begin{equation}
  \Delta t = \nu^{-1},\qquad
  \alpha_{\rm s} = \alpha\Delta t,\qquad
  q_{\rm s} = q\Delta t,
  \label{eq:parameter-correspondence}
\end{equation}
with $0 \leq \alpha_{\rm s},q_{\rm s} \leq 1$. Write $Z_n = Z(t_n)$ at $t_n = n\Delta t$; a superscript $+$ denotes one update from a frozen old state.

A destination kernel gives the distribution of an agent's next opinion for a specified current opinion and state. Conditionally averaging each atom $\delta_{x_i^+}$ gives an exact node projection whose destination kernel depends on the labeled state $\Xi_t$ (Supp. Eq.~\eqref{eq:main-exact-node-map}). The exposure closure in Sec.~\ref{sec:pair-branch} replaces it by $K_{\chi,a}(dz \mid x;Z)$. Averaging over old node opinions then gives
\begin{equation}
  \rho_{n+1}(dz) = \int K_{\chi,a}(dz \mid x;Z_n)\rho_n(dx).
  \label{eq:closed-node-map}
\end{equation}
Kernel normalization conserves node probability. If opinion opportunities instead arrive at Poisson rate $\nu$, the corresponding strong gain--loss equation is
\begin{equation}
  \partial_t\rho(dz)
  = \nu\left[ \int K_{\chi,a}(dz \mid x;Z)\rho(dx) - \rho(dz) \right].
  \label{eq:node-jump-strong}
\end{equation}
This signed-measure equality requires no density. It embeds the finite-count destination law in continuous time; Eq.~\eqref{eq:closed-node-map} advances regularly spaced synchronous opportunities.

An edge records both adjacency and endpoint opinions, so simultaneous rewiring and opinion motion produce a mixed increment. Expanding the new adjacency and the two moved endpoints gives the exact signed-measure identity
\begin{equation}
  E_N^+ - E_N
  = \Delta E_{N,\rm op} + \Delta E_{N,\rm rw} + \Delta E_{N,\rm mix}.
  \label{eq:edge-event-decomposition}
\end{equation}
The terms move the endpoints of old edges, replace targets at old opinions, and correct the replacement increment for simultaneous opinion motion, respectively. Supp. Sec.~\ref{sec:supp-channel-split} gives their event sums after pairing with test functions.

An existing edge conditions its source's exposure on its target, and shared neighbors or event variables can couple endpoint motion. Let $K^{E,\rm mic}$ be the joint destination kernel for the two endpoints conditional on an old edge and the labeled state. Suppressing those conditions and the rule indices, its exact decomposition is
\[
  \begin{aligned}
    K^{E,\rm mic}
      &=K^{E,\rm mic}_1\otimes K^{E,\rm mic}_2+\Gamma,\\
    \Gamma(\cdot,\Omega)&=\Gamma(\Omega,\cdot)=0.
  \end{aligned}
\]
Here the two marginal kernels retain edge conditioning, and $\Gamma$ contains their dependence. We replace each marginal by the population kernel and omit $\Gamma$, giving
\begin{equation}
  K^E_{\chi,a}(dz,dw \mid x,y;Z)
  := K_{\chi,a}(dz \mid x;Z)K_{\chi,a}(dw \mid y;Z).
  \label{eq:closed-edge-jump-kernel}
\end{equation}
This neglects both the focal edge's effect on exposure and endpoint dependence (Supp. Sec.~\ref{sec:supp-edge-closure}). At fixed degree and finite exposure lengths, increasing $N$ does not remove these assumptions.

Opinion motion transports edge mass by changing both endpoint opinions while keeping adjacency fixed. For any finite signed edge measure $M$, define the frozen endpoint transport by
\begin{align}
  \mathcal T[Z]M
  &:= \iint K^E_{\chi,a}(\cdot,\cdot \mid x,y;Z)M(dx,dy),
  \label{eq:edge-transport-definition}\\
  E^+_{\rm op} &= \mathcal T[Z]E.
  \label{eq:closed-edge-map}
\end{align}
The second line gives the resulting opinion-only edge update. With the opinion-opportunity clock, its strong evolution is
\begin{equation}
  \begin{aligned}
    \left. \partial_tE(dz,dw) \right|_{\rm op} & = \nu(\mathcal T[Z]E)(dz,dw) \\
                                               & \quad - \nu E(dz,dw).
  \end{aligned}
  \label{eq:edge-op-jump-strong}
\end{equation}
At frozen opinions, one accepted replacement removes a discordant target and adds a concordant target at the same source. This paired gain--loss preserves the source's outgoing edge count. Let $h_a(x)$ be its eligibility probability and $g_a(dy \mid x),\ell(dy \mid x)$ the conditional gained- and lost-target laws. Averaging the paired gain and loss over receivers gives
\begin{align}
  \mathcal J_a[Z](dx,dy)
  &:= \rho(dx)h_a(x)[g_a(dy \mid x) - \ell(dy \mid x)],
  \label{eq:rewiring-increment-definition}\\
  E^{\rm rw}-E &= q_{\rm s}\mathcal J_a[Z],
  \label{eq:closed-rewiring-step}\\
  \left.\partial_tE\right|_{\rm rw}
  &= q\mathcal J_a[Z]=:\mathcal R_a[Z].
  \label{eq:rewiring-flux}
\end{align}
The last line uses acceptance-thinned Poisson opportunities, with $\nu q_{\rm s}=q$. Both target laws have unit mass on active rows, so $\mathcal J_a(dx,\Omega)=0$: replacement preserves the number of outgoing edges at each source. Section~\ref{sec:rewiring-closure} derives $h_a,g_a,\ell$ from the exposure law.

The microscopic replacement event and opinion motion share a realized list. We approximate the motion of gained and lost endpoints by the old-edge kernel, dropping the conditioning on the realized replacement. This motion--rewiring closure gives $E^+=\mathcal T E^{\rm rw}=\mathcal T(E+q_{\rm s}\mathcal J)$. With $I$ denoting the identity operator and indices suppressed, its increment is
\begin{equation}
  \begin{aligned}
    E^+ - E & = (\mathcal T - I)E + q_{\rm s}\mathcal J\\
            & \quad + q_{\rm s}(\mathcal T - I)\mathcal J.
  \end{aligned}
  \label{eq:edge-channel-decomposition}
\end{equation}
The terms correspond to Eq.~\eqref{eq:edge-event-decomposition}. The last approximates the synchronous mixed increment and is $O(\alpha_{\rm s}q_{\rm s})$ for Lipschitz observables (Supp. Sec.~\ref{sec:supp-motion-rewiring-closure}).

Collecting the node and edge updates gives the measure map used for the reported results:
\begin{equation}
  \begin{aligned}
    E_n^{\rm rw}   & = E_n + \Delta t\,\mathcal R_a[Z_n],                          \\
    \rho_{n+1}(dz) & = \int K_{\chi,a}(dz \mid x;Z_n)\rho_n(dx),                   \\
    E_{n+1}(dz,dw) & = \iint K^E_{\chi,a}(dz,dw \mid x,y;Z_n) E_n^{\rm rw}(dx,dy).
  \end{aligned}
  \label{eq:complete-measure-system}
\end{equation}
All fields and kernels are evaluated at $Z_n$. The edge update depends on $\rho_n$ through the exposure laws and the source weighting in $\mathcal R_a$. The intermediate replacement field changes the mass supplied to transport; exposure laws stay fixed during the opportunity. Kernel normalization and zero source-row replacement preserve $\rho(\Omega) = 1$, $E(\Omega^2) = \bar k$, and $E(dx,\Omega) = \bar k\rho(dx)$. Supp. Secs.~\ref{sec:supp-edge-closure} and~\ref{sec:supp-measure-invariants} prove the row constraint and positivity.

If opinion and replacement opportunities instead use independent clocks, their strong contributions add:
\begin{equation}
  \begin{aligned}
    \partial_tE(dz,dw) & = \nu\big[ (\mathcal T[Z]E)(dz,dw) - E(dz,dw) \big] \\
                       & \quad + \mathcal R_a[Z](dz,dw).
  \end{aligned}
  \label{eq:edge-jump-strong}
\end{equation}
Together with Eq.~\eqref{eq:node-jump-strong}, this gives the additive jump system. It omits the synchronous term $q(\mathcal T-I)\mathcal J_a$, of size $O(\alpha q\Delta t)$ for Lipschitz observables. The systems share the leading small-update evolution but differ at finite $\Delta t$. Supp. Sec.~\ref{sec:supp-poissonization} gives the derivation and grid equations; the local partial differential equation (PDE) requires further approximations.

\subsection{Finite-exposure kernels}
\label{sec:pair-branch}

\subsubsection{Followee and recommendation laws}
\label{sec:pair-kernel}

Disintegration of the edge measure defines the one-item followee law:
\begin{equation}
  E(dx,dy) = \bar k\rho(dx)n(dy \mid x;Z).
  \label{eq:neighbor-disintegration}
\end{equation}
Thus $n(dy \mid x;Z)$ is the opinion distribution of a followee of a source with opinion $x$; where densities exist, its density is $E(x,y)/[\bar k\rho(x)]$. Zero-mass rows are assigned $\rho$. Algorithm $a$ supplies a normalized recommendation law, written as
\begin{equation}
  r_a(dy \mid x;Z) =
  \frac{w_a(x,y;Z)\rho(dy)}{\int w_a(x,z;Z)\rho(dz)},
  \qquad w_a \geq 0.
  \label{eq:weighted-kernel-example}
\end{equation}
Zero normalizations use $\rho$. Random recommendation has $w_R = 1$. Opinion recommendation uses $w_a = w_O$, whereas the pair-level structural proxy L0 uses $w_a = S_{\rm L0}^{\zeta}$, with
\begin{align}
  w_O(x,y)        & = \left[ 1 - \frac{|x - y|}{\tau_{\rm R}} \right]_+^{\zeta}, \label{eq:result-opinion-score} \\
  S_{\rm L0}(x,y) & = \int n(u \mid x)n(u \mid y)\,du. \label{eq:result-structure-score}
\end{align}
Here $[u]_+ = \max(u,0)$, $\tau_{\rm R}$ is the opinion-score support radius, and $\zeta > 0$ is the personalization exponent; the overlap formula uses density states. For atomic states, the numerical L0 proxy first aggregates each followee law over the physical opinion cells and takes the overlap of the resulting histograms (Supp. Sec.~\ref{sec:supp-moving-kernel}). Opinion1 and Structure1 use $\zeta=1$, while Opinion4 and Structure4 use $\zeta=4$. A larger exponent gives greater relative weight to high-score candidates without changing the opinion-score support radius. These recommendation rules have no additional uniform-random fraction. Microscopic sampling is without replacement and respects account-level candidate restrictions. Its structural score is an integer common-neighbor count, for which L0 is a closure proxy. Supp. Sec.~\ref{sec:supp-structural-score} details that difference; Sec.~\ref{sec:supp-computational-design} specifies the matched comparisons.

\subsubsection{Finite-count destination kernel}
\label{sec:finite-step-operators}

Fix the old state $Z$ and a receiver opinion $x$. A realized exposure list $\mathcal L$ contains $k_{\rm N}$ followee opinions and $k_{\rm R}$ recommendation opinions, with repeated occurrences retained. Here \emph{finite exposure} refers to these list lengths per opportunity, independently of population size, physical update size, or numerical resolution. Let $C$ be its concordant count and $\delta_1,\ldots,\delta_C$ the displacements $y - x$ of those concordant items. For $C > 0$, write $\bar\delta = C^{-1}\sum_{j=1}^C \delta_j$. The destination laws conditional on this list are
\begin{equation}
  \begin{aligned}
    R_H(dz \mid x,\mathcal L) & = \delta_{x+\alpha_{\rm s}\bar\delta}(dz),            \\
    R_D(dz \mid x,\mathcal L) & = \frac1C\sum_{j=1}^C\delta_{x+\alpha_{\rm s}\delta_j}(dz).
  \end{aligned}
  \label{eq:list-conditioned-destination}
\end{equation}
These are the destination-law forms of the microscopic HK and Deffuant updates in Eqs.~\eqref{eq:micro-hk} and~\eqref{eq:micro-deffuant}: HK moves to the list-average destination, while Deffuant chooses uniformly among the item destinations. For $C = 0$, both laws are $\delta_x$.

To average over lists using the retained state, let $\mathcal Q_a[Z](d\mathcal L \mid x)$ denote the joint law of all exposure opinions before confidence filtering. The finite-exposure closure replaces the exact labeled list law $\mathcal Q^{\rm mic}_a(d\mathcal L \mid x;\Xi_t)$ by the product law
\begin{equation}
  \begin{aligned}
    \mathcal Q_a[Z](d\mathcal L \mid x) & = \bigotimes_{r=1}^{k_{\rm N}}n(dy_{{\rm N},r} \mid x;Z)                \\
                                        & \quad \otimes \bigotimes_{s=1}^{k_{\rm R}}r_a(dy_{{\rm R},s} \mid x;Z).
  \end{aligned}
  \label{eq:exposure-law-closure}
\end{equation}
Conditional on $x,Z$, list items are independent within and between the two sources. The followee law $n$ retains source--target opinion dependence through $E$; the product closure discards receiver-specific neighborhoods, account identities, sampling-without-replacement effects, and dependence among items.

Average $R_\chi$ over this law and group lists by their concordant source counts. Set $\kappa_{\rm N}=n$ and $\kappa_{{\rm R},a}=r_a$, with single-item concordance probability $p_\eta(x)$ for source $\eta\in\{\mathrm N,\mathrm R\}$. Then $C_\eta\sim\operatorname{Bin}(k_\eta,p_\eta)$ independently across sources. For $A_{uv}=\{C_{\rm N}=u,C_{\rm R}=v\}$, define
\begin{equation}
  \omega_{uv,a}(x)=\Pr_{\mathcal Q}(A_{uv}\mid x;Z).
  \label{eq:finite-count-law}
\end{equation}
On a positive-weight event with $u+v>0$, let $\Lambda^H_{uv,a}(d\delta\mid x)$ be the conditional law of the list-average displacement and $\Lambda^D_{uv,a}$ that of a uniformly selected concordant displacement. Set both laws to $\delta_0$ for $u=v=0$. Total expectation gives
\begin{equation}
  \begin{aligned}
    K_{\chi,a}(dz \mid x;Z) & = \sum_{u=0}^{k_{\rm N}}\sum_{v=0}^{k_{\rm R}}\omega_{uv,a}(x)\\
    &\quad\times\int\delta_{x+\alpha_{\rm s}\delta}(dz)\,\Lambda^\chi_{uv,a}(d\delta\mid x).
  \end{aligned}
  \label{eq:finite-exposure-kernel}
\end{equation}
The atom $\omega_{00,a}(x)\delta_x$ retains empty concordant lists; zero-weight count events are omitted. Supp. Sec.~\ref{sec:supp-finite-list} derives the mixture and its conditional laws, with a worked example in Supp. Fig.~\ref{fig:supp-finite-list-example}.

\paragraph{Shared mean and different fluctuations.}
On a fixed list with $C>0$, uniform selection has mean displacement $C^{-1}\sum_j\delta_j = \bar\delta$, equal to HK averaging. To evaluate this mean over lists, the single-item concordance probabilities and conditional mean displacements are
\begin{equation}
  \begin{aligned}
    p_\eta(x) & = \int H_\epsilon(x,y)\kappa_\eta(dy \mid x),                          \\
    m_\eta(x) & = \frac{\int H_\epsilon(x,y)(y - x)\kappa_\eta(dy \mid x)}{p_\eta(x)}.
  \end{aligned}
  \label{eq:channel-moments}
\end{equation}
We set $m_\eta = 0$ when $p_\eta = 0$. Given a nonempty count pair $(u,v)$, both rules therefore have conditional mean $(u m_{\rm N} + v m_{{\rm R},a})/(u + v)$. Averaging over counts gives
\begin{equation}
  \bar\delta_a(x) = \sum_{u+v>0}\omega_{uv,a}(x)
  \frac{u m_{\rm N}(x) + v m_{{\rm R},a}(x)}{u + v}.
  \label{eq:finite-exposure-mean-displacement}
\end{equation}
Let $\Delta_x^\chi$ denote the unscaled displacement drawn from this count mixture, including zero on an empty list. Its mean $\bar\delta_a=\mathbb E[\Delta_x^\chi\mid x]$ is common to both rules. It is an expectation of a random ratio, not a ratio of mean exposure sums. The difference between the Deffuant and HK second raw moments is the expected within-list variance, so $G_{D,a}\ge G_{H,a}$ for $G_{\chi,a}(x)=\mathbb E[(\Delta_x^\chi)^2\mid x]$. Supp. Sec.~\ref{sec:supp-finite-list} proves this identity and gives explicit moments.

\subsubsection{Replacement eligibility and gain--loss}
\label{sec:rewiring-closure}

The replacement probabilities follow from the same independent lists. Write $d(x) = 1-p_{\rm N}(x)$ for the probability of a discordant followee and use $p_{{\rm R},a}(x)$ for the probability of a concordant recommendation. In terms of the concordant counts, eligibility means $u<k_{\rm N}$ and $v>0$. Independence gives the probability of finding at least one item of each type:
\begin{equation}
  h_a(x) = [1 - (1 - d(x))^{k_{\rm N}}]
           [1 - (1 - p_{{\rm R},a}(x))^{k_{\rm R}}].
  \label{eq:rewiring-eligibility}
\end{equation}
The two factors give the probabilities of an eligible loss and an eligible gain. Conditional on both being present, uniform selection among eligible occurrences gives the normalized target laws:
\begin{equation}
  \begin{aligned}
    \ell(dy \mid x;Z) & = \frac{[1 - H_\epsilon(x,y)]n(dy \mid x;Z)}{d(x)}, \\
    g_a(dy \mid x;Z)  & = \frac{H_\epsilon(x,y)r_a(dy \mid x;Z)}{p_{{\rm R},a}(x)}.
  \end{aligned}
  \label{eq:rewiring-gain-loss}
\end{equation}
Rows with $h_a = 0$ are inactive. Together these laws specify $\mathcal J_a$ in Eq.~\eqref{eq:rewiring-increment-definition}. Pairing gain with loss preserves every source row. Rewiring changes $E$ immediately and changes subsequent opinion exposure through $n$.

\subsection{Numerical implementation}
\label{sec:closed-computation}

Partition $\Omega$ into $B$ physical cells and retain at most two moving supports per cell after each opportunity. Store positions $x_i$, node masses $m_i$, and directed-edge masses $E_{ij}$, with $E\boldsymbol1=\bar k m$; $i,j$ index supports. Confidence and opinion-based scores use these positions. Algorithm~\ref{alg:measure-map} advances one synchronous opportunity from the old state.

\begin{algorithm}[htbp]
  \caption{One opportunity with moving supports}
  \label{alg:measure-map}
  \small
  \begin{algorithmic}[1]
    \Require Supports and masses $(x_n,m_n,E_n)$, rule $\chi$, recommendation $a$, fractions $\alpha_{\rm s},q_{\rm s}$
    \Ensure Updated supports and masses $(x_{n+1},m_{n+1},E_{n+1})$
    \State $n_{ij}\gets E_{n,ij}/(\bar k m_{n,i})$
    \State Compute $r_{a,ij}$ and $H_{ij}=\boldsymbol1_{\{|x_{n,i}-x_{n,j}|\leq\epsilon\}}$.
    \State Compute $p_\eta,m_\eta,s_\eta,\omega_{uv,a}$ from Eqs.~\eqref{eq:channel-moments},~\eqref{eq:supp-concordant-second-moment}, and~\eqref{eq:finite-count-law}.
    \State Generate destination packets from the finite-count HK normal law or Deffuant atomic partner law.
    \State Compute $h_{a,i},g_{a,ij},\ell_{ij}$ using Eqs.~\eqref{eq:rewiring-eligibility} and~\eqref{eq:rewiring-gain-loss}.
    \State $J_{ij}\gets m_{n,i}h_{a,i}(g_{a,ij}-\ell_{ij})$
    \State $E_n^{\rm rw}\gets E_n+q_{\rm s}J$
    \State Compress packets to at most two supports per cell, preserving aggregate node mass, mean, and variance; define $x_{n+1}$.
    \State Form the common source-to-support matrix $T$ by the mass-quantile coupling in Supp. Sec.~\ref{sec:supp-moving-compression}.
    \State $m_{n+1}\gets T^\top m_n$
    \State $E_{n+1}\gets T^\top E_n^{\rm rw}T$
  \end{algorithmic}
\end{algorithm}

The nonnegative, row-stochastic matrix $T$ maps old supports to new supports. Its transpose transports node mass; left and right multiplication transport the two edge coordinates. Since $J\boldsymbol1=0$, the common $T$ preserves node and edge masses and the source-row constraint. All packet laws and replacement fields use $Z_n$.

HK uses a moment-matched normal law for each nonempty conditional average; Deffuant retains the accepted atomic partner law. Both retain the empty-list atom. Compression preserves aggregate cell moments but can change source-conditioned moments and the edge joint law. Supp. Sec.~\ref{sec:supp-numerical-implementation} gives the derivation, comparison with fixed-grid deposition, and implementation settings. These numerical approximations remain distinct from the exposure, endpoint, motion--rewiring, and L0 closures.

\subsection{Effective rates and time scaling}
\label{sec:parameter-channels}

The shared exposure law determines opinion displacement and replacement eligibility. With opinions frozen ($\alpha=0$), each accepted replacement removes one discordant edge among $k_{\rm N}$ outgoing edges. Writing $d_n=1-p_{{\rm N},n}$ gives
\begin{equation}
  \frac{d_{n+1}(x)-d_n(x)}{\Delta t}
  =-\frac{q}{k_{\rm N}}h_a(x;Z_n),
  \label{eq:frozen-discordance-clock}
\end{equation}
where $h_a$ is given by Eq.~\eqref{eq:rewiring-eligibility}. This identity holds on occupied source rows even when recommendation concordance changes with the state.

The removal rate averaged over existing edges is $qh_a/k_{\rm N}$. For $q>0$, it approaches $q/k_{\rm N}$ when $(1-d)^{k_{\rm N}}\ll1$ and $(1-p_{{\rm R},a})^{k_{\rm R}}\ll1$. These saturation conditions concern the availability of eligible items and are separate from a small physical update. Among discordant edges the rate is $qh_a/(k_{\rm N}d)$ for $d>0$; when $k_{\rm N}d\ll1$, it instead approaches $q[1-(1-p_{{\rm R},a})^{k_{\rm R}}]$. These rates describe replacement before endpoint transport. Both list lengths enter eligibility and the finite-list drift $\bar\delta_a$, while $k_{\rm N}$ also sets the fraction $1/k_{\rm N}$ replaced per accepted event. Equal removal rates therefore need not imply equal opinion motion.

For moving opinions, the full measure map [Eq.~\eqref{eq:complete-measure-system}] retains both list lengths in $K_{\chi,a}$ and $h_a$, without a small-update or saturated-eligibility approximation. For $\alpha>0$, define $\tau=\alpha t$ and $r=q/\alpha$. Then $\Delta\tau=\alpha_{\rm s}$ and $q\Delta t=r\Delta\tau$. Its leading small-update evolution is
\begin{equation}
  \partial_\tau Z=\mathcal A_a(Z)+r\mathcal B_a(Z),
  \qquad Z=(\rho,E).
  \label{eq:parameter-time-rescaling}
\end{equation}
Here $\mathcal A_a=(\mathcal A_{\rho,a},\mathcal A_{E,a})$ transports node and edge opinions with mean displacement $\bar\delta_a$ from Eq.~\eqref{eq:finite-exposure-mean-displacement}, and $\mathcal B_a=(0,\mathcal J_a)$. At fixed $r$, recommendation, confidence, lengths, and initial state, second-moment and synchronous motion--rewiring terms give $O_r(\alpha_{\rm s})$ weak corrections. HK and Deffuant share the leading transport and differ in finite-step moments. This is a frozen-state weak expansion; trajectory error bounds additionally require regularity and stability. The full eligibility factor remains in $\mathcal B_a$. Thus $r$ controls leading competition at fixed lengths, while $r/k_{\rm N}$ approximates row-average removal only under saturated eligibility.

Recommendations exactly at the receiver add concordant items without adding displacement. At a fixed state, increasing $k_{\rm R}>0$ therefore dilutes followee-driven displacement while preserving replacement eligibility. Supp. Sec.~\ref{sec:supp-parameter-scaling} derives this case and the weak expansion; its Fig.~\ref{fig:supp-list-length-removal} separates list eligibility from removal coefficients across exposure budgets. Section~\ref{sec:supp-scaling-protocol} gives numerical comparisons.

\subsection{Energy observables and relaxation measures}
\label{sec:interaction-energy}

Integrating reciprocal attraction proportional to the opinion gap gives a quadratic potential within confidence and a plateau beyond it. With zero energy at equal opinions,
\begin{equation}
  w_\epsilon(z) = \frac12\min\{z^2,\epsilon^2\},\qquad
  W_\epsilon(z) = \mathcal E_\star w_\epsilon(z).
  \label{eq:energy-kernel}
\end{equation}
For the dimensionless opinion coordinate, $\mathcal E_\star$ supplies energy units; its absolute calibration is external to the model. Numerical energies use units of $\mathcal E_\star$.

The population-pair interaction energy and the mean energy per directed edge are
\begin{align}
  \mathcal U_\rho[\rho] & = \frac12\iint W_\epsilon(x - y)\rho(dx)\rho(dy), \label{eq:population-interaction-energy} \\
  \mathcal U_E[E]       & = \frac1{\bar k}\iint W_\epsilon(x - y)E(dx,dy). \label{eq:edge-interaction-energy}
\end{align}
The factor $1/2$ counts symmetric population pairs once; directed edges have no such factor. The population landscape $\Phi_\rho$ and source-conditioned edge landscape $\Phi_E$ average over different partners:
\begin{align}
  \Phi_\rho(x) & = \int W_\epsilon(x - y)\rho(dy), \label{eq:population-energy-landscape} \\
  \Phi_E(x)    & = \int W_\epsilon(x - y)n(dy \mid x). \label{eq:edge-energy-landscape}
\end{align}
Here $\Phi_\rho=\delta\mathcal U_\rho/\delta\rho$, whereas $\Phi_E$ is a source-conditioned mean over followees, not a variational derivative of $\mathcal U_E$. Zero-mass rows follow Eq.~\eqref{eq:neighbor-disintegration}. Supp. Sec.~\ref{sec:supp-interaction-energy} derives these identities and separates endpoint dependence from target-degree bias.

Because $\mathcal U_E$ is linear in $E$, substituting $E_n^{\rm rw} - E_n = q_{\rm s}\mathcal J_a[Z_n]$ into its definition gives the pre-transport replacement budget:
\begin{equation}
  \begin{aligned}
    & \frac{\mathcal U_E[E_n^{\rm rw}] - \mathcal U_E[E_n]}{\Delta t}                              \\
    & \quad = \frac q{\bar k}\int\rho_n(dx)h_a(x) \big[ \langle W_\epsilon(x - \cdot)\rangle_{g_a} \\
    & \hspace{9em} - \langle W_\epsilon(x - \cdot)\rangle_\ell \big] \leq 0.
  \end{aligned}
  \label{eq:rewiring-energy-dissipation}
\end{equation}
The row-average removal rate weights the conditional mean energy drop from a loss at plateau energy to a concordant gain (Supp. Fig.~\ref{fig:supp-finite-list-example}d). Subsequent endpoint transport can increase $\mathcal U_E$. Directed exposure and recommendation also need not generate a gradient flow of $\mathcal U_\rho$. Supp. Sec.~\ref{sec:supp-energy-measure-increments} gives the complete finite-increment budgets.

For point clusters of masses $m_j$ separated by more than $\epsilon$, within-cluster pairs have zero energy and between-cluster pairs all have plateau energy. Their total pair weight is $1 - \sum_jm_j^2$, giving
\begin{equation}
  \mathcal U_\rho = \frac{\mathcal E_\star\epsilon^2}{4}
  \left( 1 - \sum_jm_j^2 \right).
  \label{eq:energy-separated-clusters}
\end{equation}
Further separation leaves this value unchanged, while changes in cluster masses or their merging can change the terminal energy. Energy measures confidence-scale disagreement; we complement it with opinion variance and excess concordance. The concordant-edge fraction is
\begin{equation}
  H_E=\frac1{\bar k}\iint H_\epsilon(x,y)E(dx,dy).
  \label{eq:collective-edge-concordance}
\end{equation}
Subtracting $\iint H_\epsilon(x,y)\rho(dx)\rho_{\rm in}(dy)$ gives excess concordance relative to independent pairing with the actual endpoint marginals.

\subsubsection{Integrated energy-relaxation times}
\label{sec:direct-energy-times}

For $X \in \{\rho,E\}$ and a reference energy $c$ with $\mathcal U_X(0)\ne c$, define the normalized residual $S_X(t;c)$. With the asymptotic reference energy $c_X$ and a positive initial drop, define the integrated energy-relaxation time, abbreviated to relaxation time when the observable is unambiguous, by
\begin{equation}
  \begin{aligned}
    S_X(t;c) &= \frac{\mathcal U_X(t) - c}{\mathcal U_X(0) - c}, \\
    \overline T_X &= \int_0^\infty S_X(t;c_X)\,dt.
  \end{aligned}
  \label{eq:energy-survival-normalization}
\end{equation}
This integral measures the cumulative persistence of normalized energy relative to its terminal level. For an absolutely continuous, nonincreasing residual from 1 to 0 with finite integral, it equals the energy-weighted mean release time. Nonmonotone responses retain signed contributions; substantial positive--negative cancellation can limit the interpretation as a single relaxation duration. Supp. Sec.~\ref{sec:supp-integrated-time} derives the release-weighted identity and time-rescaling relations.

Numerically, we estimate the relaxation time over a finite observation window using an empirical terminal reference, and report its value in scaled time:
\begin{equation}
  \begin{aligned}
    \overline T_X^{[0,T]}(c_X^{\rm ref})
    &= \int_0^T S_X(t;c_X^{\rm ref})\,dt,\\
    \widehat\Theta_X &= \alpha\overline T_X^{[0,T]}(c_X^{\rm ref}).
  \end{aligned}
  \label{eq:restricted-energy-area}
\end{equation}
Throughout the results, relaxation times refer to these finite-window estimates, whose accuracy depends on the terminal reference and unobserved tail. Separate node and edge times identify which normalized energy response contributes to a change in their ratio. Raw energies accompany these estimates to retain endpoint differences. Full-energy trajectory discrepancies instead use $D_X$ [Supp. Eq.~\eqref{eq:supp-normalized-energy-gap}], with constant continuation of shorter records approximating unobserved tails. Supp. Secs.~\ref{sec:supp-mean-release}--\ref{sec:supp-conditional-ensembles} give estimation and uncertainty details.

\begin{figure*}[!tbp]
  \centering
  \includegraphics[width=\textwidth]{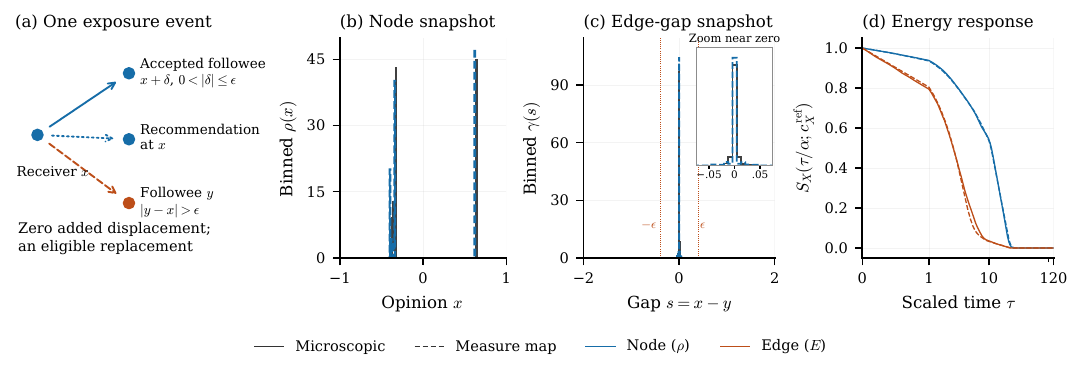}
  \caption{Finite exposure and coupled responses for HK Opinion4, $N=500$, $\epsilon=0.4$, and $r=2$. (a) A recommendation at the receiver adds no displacement but increases the concordant count and supplies a replacement for a discordant followee. At $\tau=24$, (b) binned node densities and (c) normalized edge opinion-gap densities $\gamma(s)$ for $s=x-y$ (source minus target), projected from $E/\bar k$. (d) Normalized residual-energy histories $S_X(\tau/\alpha;c_X^{\rm ref})$ through $\tau=120$. Solid curves show one microscopic process; dashed curves show the measure map initialized from the same empirical measures. Each energy reference is its curve's final-10\% median. Other parameters follow Sec.~\ref{sec:comparison-design}.}
  \label{fig:coupled-intuition}
\end{figure*}

\begin{figure*}[!tbp]
  \centering
  \includegraphics[width=\textwidth]{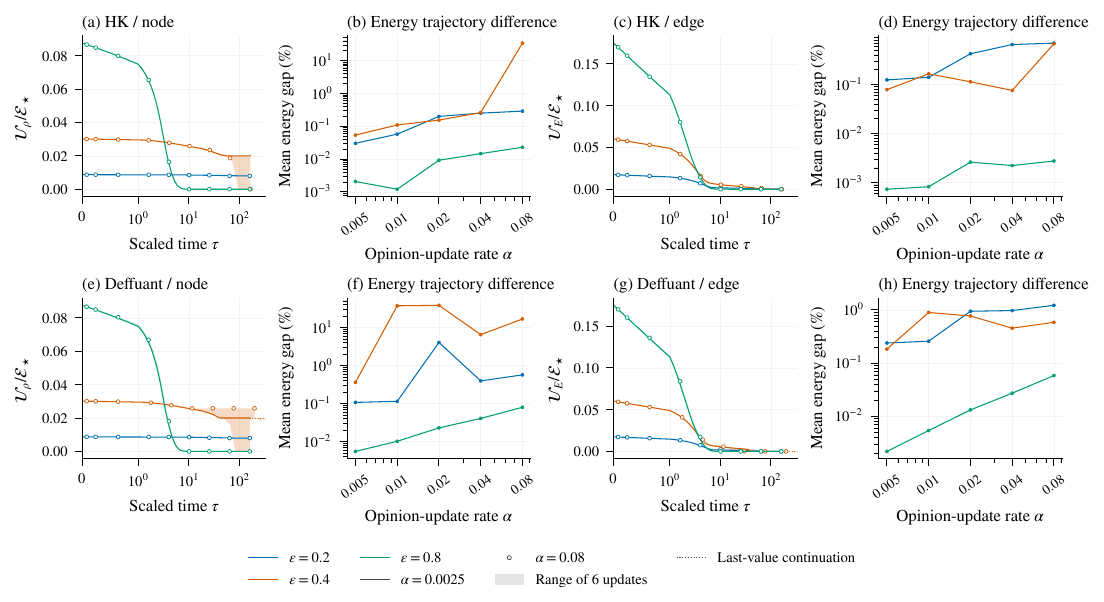}
  \caption{Decreasing-update comparison for Opinion4 at $r=2$. Rows are HK and Deffuant; columns show raw node energy, node discrepancy, raw edge energy, and edge discrepancy. Colors denote $\epsilon=0.2,0.4,0.8$. Solid curves use $\alpha=0.0025$ and hollow markers $\alpha=0.08$; shading spans all six tested updates and is a calculated range. Discrepancies are $100D_X$ against $\alpha_{\rm ref}=0.0025$ [Supp. Eq.~\eqref{eq:supp-normalized-energy-gap}]. Dotted tails hold the shorter record at its last value through the later endpoint. Other parameters follow Sec.~\ref{sec:comparison-design}.}
  \label{fig:rate-scaling}
\end{figure*}

\begin{figure*}[!tbp]
  \centering
  \includegraphics[width=\textwidth]{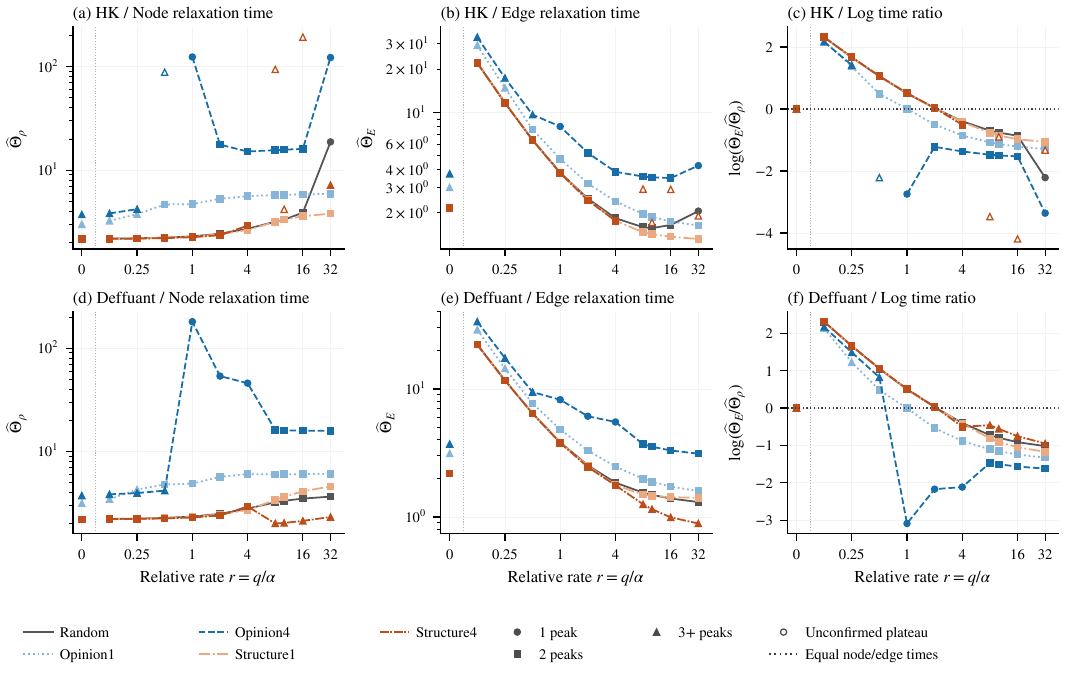}
  \caption{Node and edge integrated energy-relaxation times at $\epsilon=0.4$. Rows are HK and Deffuant; columns show node and edge relaxation times, and their log ratio $\Delta_a$. Each estimate uses its curve's own final-10\% median reference and observed horizon. Circles, squares, and triangles denote one, two, and at least three recorded terminal peaks. Hollow markers denote unconfirmed terminal plateaus; adjacent connecting segments are omitted. Ratio confirmation requires both channel plateaus. The dotted zero line marks equal node and edge relaxation times. The $q=0$ boundary is shown separately. Other parameters follow Sec.~\ref{sec:comparison-design}.}
  \label{fig:mean-recommendation-clocks}
\end{figure*}

\begin{figure*}[!tbp]
  \centering
  \includegraphics[width=\textwidth]{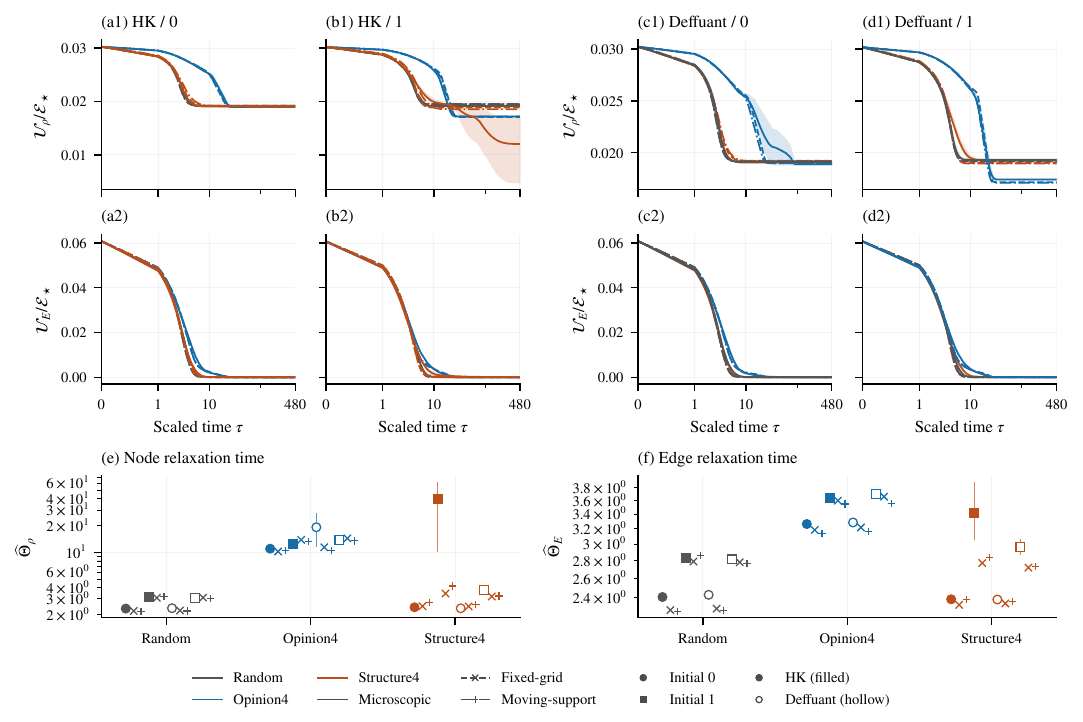}
  \caption{Microscopic dynamics and matched measure map predictions at $\epsilon=0.4$, $N=500$, and $r=2$. Top rows show raw node and edge energies for HK/0, HK/1, Deffuant/0, and Deffuant/1; 0/1 labels initial states. Microscopic curves average all eight processes per state and recommendation rule, with conditional 95\% whole-process pointwise bootstrap bands. Line styles distinguish the mean and two predictions. Time is linear to $\tau=1$, then logarithmic. Bottom panels show node (e) and edge (f) integrated energy-relaxation times through $\tau=480$, using each curve's own final-10\% median reference. Microscopic estimates and bootstrap intervals are calculated from mean curves; predictions are deterministic points. Circles/squares denote initial states, filled/hollow markers HK/Deffuant, crosses fixed-grid predictions, and plus signs moving-support predictions. All processes are retained without peak-count selection. Other parameters follow Sec.~\ref{sec:comparison-design}.}
  \label{fig:mean-micro-validation}
\end{figure*}

\begin{figure*}[!tbp]
  \centering
  \includegraphics[width=\textwidth]{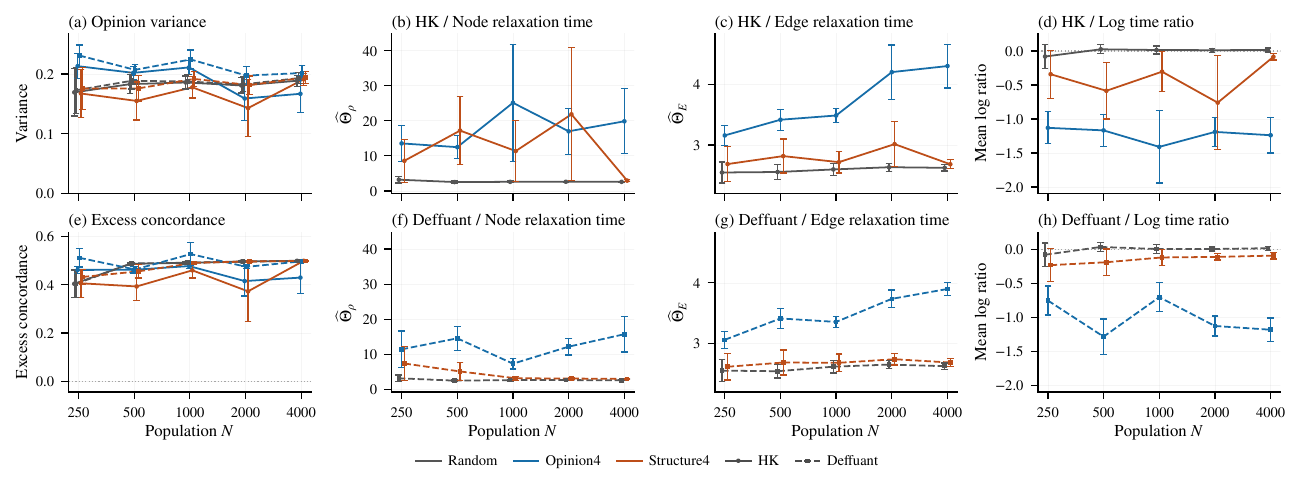}
  \caption{Microscopic structure and energy response across $N=250,500,1000,2000,4000$ at $\epsilon=0.4$ and $r=2$. (a,e) Continuous opinion variance and binned excess concordance at each process's terminal state. (b--d) HK and (f--h) Deffuant node and edge integrated energy-relaxation times, and mean processwise log relaxation-time ratios. Estimates use each process's complete observed interval and guarded tail-median reference. Colors distinguish Random/Opinion4/Structure4; line styles and markers identify update rules. Points average four processes within each initial state, then four initial states equally; bars show one standard error across initial-state means. Points and error bars are horizontally offset for visibility. All 480 processes are retained. Stopping and estimation details are given in Supp. Secs.~\ref{sec:supp-computational-design} and~\ref{sec:supp-conditional-ensembles}.}
  \label{fig:population-robustness}
\end{figure*}

\section{Results}\label{sec:results}

\label{sec:comparison-design}
The comparisons hold the exposure budgets fixed at $k_{\rm N}=15$ and $k_{\rm R}=10$ to isolate changes in relative rate and recommendation rule. Deterministic scans use the measure map at $B=241$, $\alpha=0.02$, $\Delta t=1$, and $\tau_{\rm R}=\epsilon$ unless varied explicitly; they start from a uniform node measure and random mixing, while matched predictions start from microscopic empirical measures. Supp. Table~\ref{tab:supp-comparison-designs} specifies the design-specific parameters, representations, replication, and observation windows, and Sec.~\ref{sec:supp-estimation-diagnostics} gives the relaxation-time and full-energy discrepancy estimators.

\subsection{Distinct node and edge responses under shared exposure}
\label{sec:coupled-dynamics-intuition}

The same exposure list determines opinion displacement through concordant averaging or selection and replacement eligibility through target availability. A recommendation close to the receiver can contribute little displacement while supplying a valid replacement target. Opinion updating moves both node opinions and edge endpoints; rewiring directly changes connections and feeds back into later opinion motion through exposure. The two mechanisms therefore need not produce comparable node and edge responses at equal nominal rates.

In the matched example of Fig.~\ref{fig:coupled-intuition}, separated opinion groups coexist with edges concentrated near zero opinion difference at $\tau=24$. Edge residual energy declines earlier than node residual energy in both the microscopic process and its matched prediction. Connections thus concentrate within opinion groups while the population remains differentiated.

\subsection{Relative-rate scaling in the small-update limit}
\label{sec:results-protocol}
\label{sec:parameter-scaling-results}

For \textbf{RQ1}, Eq.~\eqref{eq:parameter-time-rescaling} predicts leading-order similarity at fixed $r=q/\alpha$ when recommendation, confidence, exposure lengths, and initial state are fixed. We decrease $\alpha$ and $q=r\alpha$ together and compare full energy trajectories against $\tau=\alpha t$ using the normalized L1 discrepancy $D_X$.
For the displayed Opinion4/$r=2$ configuration, comparing $\alpha=0.005$ with 0.0025 gives discrepancies below 0.4\% across both rules, node and edge energies, and all three confidence radii (Fig.~\ref{fig:rate-scaling}).
At some updates ($\alpha=0.01$--0.08), node discrepancies can reach tens of percent at $\epsilon=0.4$ (up to about 38\%) when the recorded terminal-peak count differs from that of the reference, whereas comparisons with matching peak counts retain much smaller discrepancies.
Since $D_\rho$ compares raw energies without subtracting terminal levels, different terminal organizations contribute persistent energy gaps. The smallest tested updates thus support the predicted energy similarity within this representation, while larger updates can differ in merging histories and terminal organization.

Supp. Sec.~\ref{sec:supp-scaling-protocol} gives the decreasing-update protocol and separate spatial-resolution and quadrature controls.

\subsection{Recommendation changes node and edge energy responses}
\label{sec:energy-relaxation-results}
\label{sec:energy-landscape-results}

At fixed $r$, changing the recommendation law alters the shared exposure generated from the current node and edge measures. Opinion-based recommendation concentrates exposure close to the receiver, where concordant items can contribute little displacement while supplying replacement targets for discordant followees. In the zero-width limit, they dilute followee-driven displacement while preserving replacement eligibility (Sec.~\ref{sec:parameter-channels}). Opinion updating moves nodes and edge endpoints, while replacement changes connections; the updated measures then determine the next round of exposure. Finite-width recommendations therefore shape node and edge energy histories through this coupled feedback. Increasing $q$ at fixed $\alpha$ changes the direct replacement contribution; its effect on later node motion is mediated by the resulting exposure.

We summarize the persistence of normalized node and edge energy residuals by their relaxation-time estimates $\widehat\Theta_X$, using each curve's own terminal reference and observed window. For positive estimates, define the edge-to-node log ratio:
\begin{equation}
  \Delta_a(r)=\log\frac{\widehat\Theta_{E,a}(r)}{\widehat\Theta_{\rho,a}(r)}.
  \label{eq:energy-area-log-ratio}
\end{equation}
Zero denotes equal node and edge times; negative (positive) values denote a shorter (longer) edge time. Random is the recommendation baseline, so intersections with its curve compare recommendation rules rather than mark equal node and edge times.

For \textbf{RQ2}, Fig.~\ref{fig:mean-recommendation-clocks} shows that, at $\epsilon=0.4$ and $r=0.125$--16, both opinion-based recommendation rules give longer node and edge relaxation times than Random. Their larger proportional node increase lowers the edge-to-node ratio. This ordering persists at $r=32$ except for HK Opinion1, whose node and edge times fall below Random and whose ratio rises above it. Under opinion-based recommendation, equal estimated node and edge times occur at a smaller positive $r$ than under Random, corresponding to less nominal rewiring relative to influence; the HK Opinion4 crossing involves an unconfirmed plateau.

Opinion4 produces a sharp local peak in node relaxation time near $r=1$ under both rules, accompanied by a change from at least three recorded terminal opinion peaks to one. Such changes can alter both the energy history and its terminal reference, so the time estimate combines merging history with the endpoint reached. The smaller accompanying change in edge time produces a sharp ratio drop. Confidence also changes the ordering (Supp. Fig.~\ref{fig:supp-recommendation-confidence}).

The edge response also reflects endpoint motion, which can oppose direct replacement. At frozen opinions, replacement has a nonpositive energy increment [Eq.~\eqref{eq:rewiring-energy-dissipation}]. At $\tau=30$, the cumulative post-replacement contribution is positive in six of 90 fixed-grid trajectories and two of 90 moving-support trajectories; the latter contribution includes compression (Supp. Sec.~\ref{sec:supp-channel-landscapes}). Direct replacement loss alone therefore does not determine the full edge-energy history.

\subsection{Microscopic response contrast and prediction accuracy}
\label{sec:micro-response-results}
\label{sec:prediction-limits-results}

Matched microscopic ensembles also show a larger Opinion4/Random increase in node relaxation time than in edge relaxation time. At $\epsilon=0.4$ and $r=2$, Opinion4/Random node relaxation-time factors span 3.91--8.16 across the two rules and two initial states, versus 1.28--1.36 for edges (Fig.~\ref{fig:mean-micro-validation}). Fixed-grid and moving-support predictions also give larger node factors, 4.50--5.16 and 4.16--4.80, respectively, versus edge factors of 1.29--1.40 and 1.24--1.39. Both microscopic times increase, so the lower edge-to-node ratio reflects a larger proportional node response rather than faster edge relaxation. This ordering depends on confidence (Supp. Fig.~\ref{fig:supp-response-factors}).

The shared response contrast coexists with large node relaxation-time discrepancies. For HK Structure4, initial state 1, the microscopic node relaxation time is 40.25 (conditional 95\% interval 10.06--61.93), versus 3.445 and 4.172 for fixed-grid and moving-support predictions. All eight processes contribute, including three with one recorded terminal peak and five with two; both predictions retain two peaks. The mean energy curve thus combines outcome frequencies and their energy histories. Raw energies also retain endpoint differences hidden by own-reference normalization. In a separate comparison across matched configurations at this confidence, moving-support full-energy discrepancies reach 17.18\% for nodes and 0.1505\% for edges (Supp. Sec.~\ref{sec:supp-completed-evidence}). A grid audit that holds the microscopic ensemble fixed identifies both grid-sensitive node predictions and discrepancies remaining at the finest tested resolution (Supp. Sec.~\ref{sec:supp-distribution-failures}).

\subsection{Stationary separated opinion groups}
\label{sec:stationary-separated-groups}

The measure map admits stationary states consisting of two or more point opinion clusters separated by more than $\epsilon$, with positive masses and all edges joining equal opinions within each cluster. With no independent background diffusion and a well-defined population-supported recommendation law, accepted opinion displacements and replacement eligibility vanish. These states therefore exist across $r$ (Supp. Eq.~\eqref{eq:collective-segregated-state}); their stability and selection from general initial states remain separate dynamical questions.

\subsection{Population-size dependence of structure and energy response}
\label{sec:population-scale-results}

We next test whether collective organization and the response contrast persist across population sizes. Energy saturates beyond the confidence radius, so opinion variance and excess concordance provide complementary terminal diagnostics. Excess concordance measures preferential concordant pairing relative to independent pairing with the actual endpoint marginals (Sec.~\ref{sec:interaction-energy}).

At $\epsilon=0.4$ and $r=2$, positive mean terminal opinion variance and excess concordance indicate differentiated opinions with preferential concordant pairing under both update rules and all three recommendation rules across $N=250$--4000 (Fig.~\ref{fig:population-robustness}a,e). This ensemble pattern includes occasional near-consensus outcomes: ten of the 480 processes have terminal variance below $10^{-8}$.

Within this shared terminal pattern, recommendation rules retain different relative energy responses. For Opinion4, the mean node relaxation time exceeds the mean edge time at every tested size under both rules: mean node times span 7.32--25.12, compared with 3.06--4.30 for edges (Fig.~\ref{fig:population-robustness}b,c,f,g). Its node times also vary more across initial states than Random's, as reflected by their larger standard errors. Structure4 has negative mean log time ratios as well, but its mean node and edge times are close at $N=4000$, about 3 and 2.7, respectively, under both rules. Size dependence is not generally monotone. Thus Opinion4 retains a pronounced node--edge contrast across sizes, while Structure4 has more comparable times at the largest size.

\FloatBarrier
\section{Discussion}\label{sec:theory-discussion}

\subsection{From nominal rates to realized responses}

Adaptive-network studies establish that relative timescales affect convergence and polarization~\cite{kozma2008consensus,kan2023adaptive,nugent2023evolving}. The finite-exposure closure makes this competition conditional on the exposure available to each receiver. The ratio $r$ organizes the leading small-update dynamics under the conditions of Eq.~\eqref{eq:parameter-time-rescaling}; displacement and eligibility translate nominal rates into opinion motion and accepted replacement. Their different dependence on the shared exposure list allows unequal node and edge responses at equal nominal rates. HK and Deffuant share the conditional mean displacement, with different finite-step fluctuations.

\subsection{Recommendation and unequal responses}

The matched Opinion4/Random comparisons locate the stronger effect in node relaxation time: at $\epsilon=0.4$, a lower edge-to-node time ratio accompanies increases in both times. This contrast is consistent with the different roles of near-receiver recommendations: they can dilute opinion displacement while supplying concordant replacement targets. Replacement then changes the followee exposure driving subsequent opinion motion. Interpreting the time-ratio shift requires the two absolute times together, and raw energies to reveal endpoint differences. The signed budget also shows why edge relaxation cannot be assigned to replacement alone: endpoint motion can oppose its energy loss. This shared-exposure mechanism offers an interpretation of recommendation-dependent ordering in microscopic opinion--network simulations~\cite{zhao2026segregation}.

\subsection{Terminal organization and energy response}

Terminal opinion organization enters the response measures through the merging history and final cluster masses.
Classical microscopic HK dynamics can have nonmonotone terminal-cluster outcomes as confidence changes~\cite{hegselmann2023bounded}, while distribution-based HK calculations show sensitivity to discretization and small initial asymmetries mediated by persistent minor clusters~\cite{deffuant2024complex}.
In the present comparisons, changes in recorded peak count help explain the nonmonotone energy responses and node relaxation-time discrepancies in some matched configurations.
Relaxation times estimated with each curve's own terminal reference therefore combine release timing with the endpoint reached.

The population experiments show that a shared qualitative terminal pattern leaves substantial differences in relative response. Opinion4 retains a pronounced node--edge contrast across the tested sizes, whereas Structure4 has more comparable times at the largest size. Terminal statistics describe the organization reached; separate node and edge times summarize the persistence of normalized energy residuals. Jointly reporting them captures recommendation effects that a terminal-state classification alone would miss.

\subsection{Prediction limits and extensions}

Matched prediction discrepancies depend on the configuration and observable. The fixed-ensemble grid audit shows both grid-sensitive node predictions and discrepancies remaining at the finest tested resolution (Supp. Sec.~\ref{sec:supp-distribution-failures}). Numerical refinement and additional retained information address different limitations of the prediction.
Independent list draws, population endpoint kernels, and their use on replacement increments are constitutive closure assumptions.
Receiver-specific neighborhoods, account restrictions, and event correlations are omitted; increasing population size at fixed degree does not restore this information.
The L0 structural kernel additionally approximates account-level common-neighbor information.

Two directions follow from these prediction limits and the variation in terminal outcomes. First, we need to determine which receiver-conditioned exposure and candidate information the closure should retain to represent microscopic recommendation and the joint opinion--replacement update. For structural recommendation, nonlinear weighting also raises the question of which common-neighbor score statistics must be retained: a mean score does not determine its powered moments (Supp. Sec.~\ref{sec:supp-structural-score}). Comparisons with additional retained information would assess its contribution to prediction accuracy separately from numerical sensitivity.

Second, terminal-state prediction calls for determining which stationary organizations exist and how they are selected. The separated-cluster family in Sec.~\ref{sec:stationary-separated-groups} establishes possible endpoints; their stability and the conditions under which initial states approach them remain to be determined. For finite populations, repeated microscopic realizations from the same initial state also yield alternative outcomes, motivating conditional outcome probabilities and merging-time distributions as prediction targets. A stochastic mesoscopic description could represent these fluctuations and their contribution to node and edge relaxation-time variability.

\section{Conclusion}\label{sec:conclusion}

In this work, we developed a finite-exposure closure for the node--edge measure map, deriving opinion transitions and paired replacement from shared exposure lists.
For \textbf{RQ1}, displacement and replacement eligibility translate nominal rates into opinion motion and accepted replacement, while $r=q/\alpha$ organizes the leading small-update evolution at $\tau=\alpha t$ with fixed recommendation, confidence, list lengths, and initial state.
For \textbf{RQ2}, strongly opinion-biased recommendation increases both node and edge relaxation times relative to Random at $\epsilon=0.4$, with a larger proportional node increase and hence a lower edge-to-node time ratio.
Matched microscopic ensembles reproduce this contrast at $r=2$, while differences in terminal outcomes can limit quantitative agreement for node relaxation times.
Across the tested population sizes, Opinion4 maintains unequal node and edge responses while all three recommendation rules retain opinion differentiation and preferential concordant pairing on average.
Collective organization and energy responses thus describe complementary aspects of opinion--network coevolution.

Further work should examine which conditional information the closure needs, and how stationary-state stability and finite-system fluctuations shape terminal-state selection.

\section*{Acknowledgments}

\paragraph{Code Availability}

The code is available on GitHub in \href{https://github.com/billstark001/social-media-models}{\nolinkurl{billstark001/social-media-models}} (microscopic simulator), \href{https://github.com/billstark001/social-media-mesoscopic-models}{\nolinkurl{billstark001/social-media-mesoscopic-models}} (mesoscopic solvers), and \href{https://github.com/billstark001/extended-hk-model}{\nolinkurl{billstark001/extended-hk-model}} (experiment and analysis scripts). Implementation and usage details are provided in the respective repositories.

\paragraph{AI Use Disclosure}

GPT-\{5.6,6,6.1\} Sol via Codex assisted with language editing, manuscript organization, and plotting-code preparation. The tools were instructed to preserve the model assumptions and use existing simulation outputs. AI-assisted changes were checked against the derivations and source data, and through compilation and plotting-code reproducibility checks. The authors are responsible for the scientific content and interpretation.

\section*{Author Contributions}

J. Z. developed the model and software, conducted all simulations and analyses, prepared the figures, and wrote the original manuscript. K. S. and Y. C. contributed to the research direction through scientific discussions and critically revised the manuscript.

  \printbibliography[heading=subbibliography, title={References}]
\end{refsection}

\clearpage
\StartPaperSupplement

\begin{refsection}
  \setcounter{section}{0}
\setcounter{equation}{0}
\renewcommand{\thesection}{S\arabic{section}}
\renewcommand{\theequation}{S\arabic{equation}}
\renewcommand{\theHsection}{supp.\arabic{section}}
\renewcommand{\theHequation}{supp.\arabic{equation}}
\renewcommand{\theHfigure}{supp.\arabic{figure}}
\renewcommand{\theHtable}{supp.\arabic{table}}

\section{Supplementary derivations for the measure map}
\label{sec:supp-derivations}

The six subsections follow Secs.~\ref{sec:micro-kernel}--\ref{sec:interaction-energy} of the main text. They give the exact microscopic projections, closure assumptions, finite-list kernels, numerical implementation, parameter reduction, and energy identities. Continuous-time embeddings and local PDE representations are collected separately in Sec.~\ref{sec:supp-local-representation}; finite-window estimation begins in Sec.~\ref{sec:supp-mean-release}.

\subsection{Microscopic state and update rules}
\label{sec:supp-microscopic-step}
\subsubsection{Exact microscopic projections}
\label{sec:microscopic-kernel-construction}

The full state and its state space are
\begin{equation}
  \Xi_t = (\boldsymbol X_t,A_t),\qquad
  \boldsymbol X_t = (x_1(t),\ldots,x_N(t)),
  \label{eq:microscopic-state}
\end{equation}
with $\Xi_t \in \mathsf X_N$. The synchronous one-step law factors conditionally as
\begin{equation}
  \begin{aligned}
    \mathsf P_{N,\chi,a}(d\xi' \mid \xi) & = \Pr\{\Xi_{t+\Delta t} \in d\xi' \mid \Xi_t = \xi\}                                  \\
                                         & = P_{N,\chi,a}(d\boldsymbol x' \mid \xi) P^E_{N,\chi,a}(dA' \mid \boldsymbol x',\xi).
  \end{aligned}
  \label{eq:microscopic-transition}
\end{equation}
The second factor conditions on the new opinions, retaining dependence between opinion motion and replacement. Here one synchronous step advances physical time by $\Delta t$ as in Eq.~\eqref{eq:parameter-correspondence}. Both mechanisms use old-state exposure lists as specified in Sec.~\ref{sec:micro-kernel}.

For a uniformly sampled focal agent $I$, the opinion component gives
\begin{equation}
  K^{\rm mic}_{\chi,a}(dz \mid x;\xi)
  := \mathbb E[\delta_{x_I^+}(dz) \mid x_I = x,\Xi_t = \xi].
  \label{eq:focal-microscopic-kernel}
\end{equation}
Averaging first over the update event at fixed $\Xi_t$ and then over the uniformly sampled receiver yields the exact conditional empirical update
\begin{equation}
  \mathbb E[\rho_N(dz,t + \Delta t) \mid \Xi_t]
  = \int K^{\rm mic}_{\chi,a}(dz \mid x;\Xi_t)\rho_N(dx,t).
  \label{eq:main-exact-node-map}
\end{equation}
The kernel depends on the full labeled state. Substitution of Eqs.~\eqref{eq:micro-hk} and~\eqref{eq:micro-deffuant} retains exposure multiplicities and the no-update atom.

For a uniformly sampled existing directed edge $(I,J)$, define
\begin{equation}
  \begin{aligned}
    & K^{E,\rm mic}_{\chi,a}(dz,dw \mid x,y;\xi)              \\
    & \quad := \mathbb E[\delta_{x_I^+}(dz)\delta_{x_J^+}(dw) \\
    & \qquad\qquad \mid x_I = x,x_J = y,\Xi_t = \xi].
  \end{aligned}
  \label{eq:focal-edge-microscopic-kernel}
\end{equation}
This transports old edges at fixed adjacency. With $R_{ij} = A_{ij}^+ - A_{ij}$ from $P^E$, the complete post-step edge measure is
\begin{equation}
  E_N^+(dz,dw) = \frac1N\sum_{ij}(A_{ij} + R_{ij})
  \delta_{x_i^+}(dz)\delta_{x_j^+}(dw).
  \label{eq:main-full-edge-update}
\end{equation}
If $B_i$ indicates replacement of $i \to j$ by $i \to k$, its frozen-opinion contribution is
\begin{equation}
  \Delta E_{N,i}^{\rm rw}
  = \frac{B_i}{N}\delta_{x_i} \otimes
  (\delta_{x_k} - \delta_{x_j}).
  \label{eq:micro-signed-replacement}
\end{equation}
Its source marginal vanishes for every event. By linearity, the frozen-opinion mean depends only on the conditional gain and loss marginals; the joint choice of $j,k$ can remain dependent. Dependence on opinion motion enters the synchronous mixed increment below.

\subsubsection{Synchronous decomposition and mixed-increment bound}
\label{sec:supp-channel-split}

Write $M_i = x_i^+ - x_i$ and $R_{ij} \in \{-1,0,1\}$. Pairing Eq.~\eqref{eq:main-full-edge-update} with a test function $\psi$ and subtracting the old observable gives
\begin{equation}
  \Delta\langle\psi,E_N\rangle
  = \Delta_{\rm op} + \Delta_{\rm rw} + \Delta_{\rm mix},
  \label{eq:supp-edge-exact-three-term-identity}
\end{equation}
where $\Delta_c = \langle\psi,\Delta E_{N,c}\rangle$ for $c \in \{\mathrm{op},\mathrm{rw},\mathrm{mix}\}$ and
\begin{align}
  \Delta_{\rm op}  & = \frac1N\sum_{ij}A_{ij} [\psi(x_i + M_i,x_j + M_j) - \psi(x_i,x_j)],\notag                           \\
  \Delta_{\rm rw}  & = \frac1N\sum_{ij}R_{ij}\psi(x_i,x_j),\notag                                                          \\
  \Delta_{\rm mix} & = \frac1N\sum_{ij}R_{ij} [\psi(x_i + M_i,x_j + M_j) - \psi(x_i,x_j)]. \label{eq:supp-edge-mixed-term}
\end{align}
The first term moves the endpoints of old edges, the second replaces targets at old opinions, and the third corrects the replacement increment for simultaneous opinion motion. For a test function with Lipschitz constant $L_\psi$ in the sum norm, the bounded-confidence step satisfies $|M_i| \leq \alpha_{\rm s}\epsilon$. Each accepted replacement changes two adjacency entries, and each source accepts at most one replacement with probability at most $q_{\rm s}$. Hence
\begin{equation}
  \begin{aligned}
    \mathbb E|\Delta_{\rm mix}| & \leq \frac{L_\psi}{N}\mathbb E\sum_{ij}|R_{ij}|(|M_i| + |M_j|) \\
                                & \leq 4L_\psi\epsilon\,\alpha_{\rm s}q_{\rm s}.
  \end{aligned}
\end{equation}
The bound holds with shared-list dependence between motion and replacement. With $\alpha_{\rm s} = \alpha\Delta t$ and $q_{\rm s} = q\Delta t$, division by $\Delta t$ gives a contribution of order $\alpha q\Delta t$ that the additive jump system omits. The measure map retains its closed transport counterpart in Eq.~\eqref{eq:edge-channel-decomposition}.

\subsection{Node--edge state and the measure map}
\label{sec:supp-measure-equations}
\subsubsection{Edge-conditioned transport and endpoint closure}
\label{sec:supp-edge-closure}

Keeping the old adjacency $A_{ij}$ in Eq.~\eqref{eq:main-full-edge-update} defines the opinion-only field $E^+_{N,\rm op}$. Averaging its endpoint atoms under the joint microscopic kernel gives
\begin{equation}
  \begin{aligned}
    \mathbb E[E^+_{N,\rm op}(dz,dw) \mid \Xi_t] = \iint{} & K^{E,\rm mic}_{\chi,a}(dz,dw \mid x,y;\Xi_t) \\
                                                          & \times E_N(dx,dy,t).
  \end{aligned}
  \label{eq:supp-edge-conditioned-map}
\end{equation}
Suppressing the rule and recommender indices, the exact joint kernel decomposes into its endpoint marginals and a dependence remainder:
\begin{equation}
  \begin{aligned}
    K^{E,\rm mic}(dz,dw \mid x,y;\Xi) = {} & K^{E,\rm mic}_1(dz \mid x,y;\Xi)\\
    &\times K^{E,\rm mic}_2(dw \mid x,y;\Xi)\\
    &+\Gamma(dz,dw \mid x,y;\Xi).
  \end{aligned}
  \label{eq:edge-dependence-decomposition}
\end{equation}
Integrating $\Gamma$ over either destination coordinate gives zero. It therefore vanishes against tests $\psi(z,w)=f(z)+g(w)$ but can contribute to pair observables such as energy.

Conditioning on an existing edge places its target in the source's finite followee list. The closure in Eq.~\eqref{eq:closed-edge-jump-kernel} first replaces each edge-conditioned marginal by the population kernel and then removes $\Gamma$. Replacing the marginals can change single-endpoint observables. Removing the remainder drops correlations from shared neighbors, recommendations, and event variables while preserving those marginals. At fixed degree, the focal target remains one item as $N$ grows, so these remain constitutive assumptions.

The product kernel preserves the source-row constraint. If $E(dx,\Omega) = \bar k\rho(dx)$, then
\begin{equation}
  \begin{aligned}
    E^+_{\rm op}(dz,\Omega) & = \iint K(dz \mid x)K(\Omega \mid y)E(dx,dy)          \\
                            & = \bar k\int K(dz \mid x)\rho(dx) = \bar k\rho^+(dz),
  \end{aligned}
  \label{eq:supp-product-row-invariant}
\end{equation}
using kernel normalization. The paired replacement increment has zero source marginal, so the same identity holds for the full measure map.

\subsection{Finite-exposure kernels}
\label{sec:supp-kernel-construction}
\subsubsection{Recommendation laws and the L0 structural proxy}
\label{sec:supp-structural-score}

For density states, Eq.~\eqref{eq:neighbor-disintegration} reads
\begin{equation}
  n(dy \mid x;Z) = \frac{E(x,y)}{\bar k\rho(x)}\,dy,
  \qquad\rho(x) > 0.
  \label{eq:conditional-neighbor}
\end{equation}
The Opinion and L0 Structure densities in Eq.~\eqref{eq:weighted-kernel-example} are
\begin{align}
  r_{\rm O}(y \mid x)          & = \frac{\rho(y)w_O(x,y)}{\int\rho(z)w_O(x,z)\,dz}, \label{eq:result-opinion-random-kernel}                             \\
  r_{\rm S}^{\rm L0}(y \mid x) & = \frac{\rho(y)S_{\rm L0}(x,y)^\zeta}{\int\rho(z)S_{\rm L0}(x,z)^\zeta\,dz}. \label{eq:result-structure-random-kernel}
\end{align}
Zero normalizations and zero-mass followee rows use $\rho$. As in Sec.~\ref{sec:pair-kernel}, Opinion1 and Structure1 use $\zeta=1$, while Opinion4 and Structure4 use $\zeta=4$. Their list lengths, support radius, and matched initial conditions are given in Sec.~\ref{sec:supp-computational-design}.

The microscopic structural score is an integer common-neighbor count $C_{ij}$, whereas the L0 closure uses an outgoing-neighborhood opinion overlap. For nonlinear score powers,
\begin{equation}
  \mathbb E[C_{ij}^\zeta \mid Z]
  \ne \{\mathbb E[C_{ij} \mid Z]\}^\zeta
  \label{eq:supp-structure-moment-gap}
\end{equation}
in general. A normalized mean-score proxy therefore discards powered-score fluctuations and account-level candidate conditioning.

An independent sparse reconstruction gives a different mean score. If a source with opinion $x$ follows an individual target with opinion $u$ with probability approximately $\bar k n(u \mid x)/(N\rho(u))$, then two distinct sources have expected common-out-neighbor count
\begin{equation}
  \begin{aligned}
    \mathbb E[C_{ij} \mid x_i = x,x_j = y]
    \simeq \frac{\bar k^2}{N}\int_{\rho(u)>0}
    \frac{n(u \mid x)n(u \mid y)}{\rho(u)}\,du.
  \end{aligned}
  \label{eq:supp-independent-common-neighbor-count}
\end{equation}
This calculation counts individual targets under independent account edges, omitting finite-population exclusions and conditional degree correlations. The common $N$ prefactor can cancel in a normalized mean-score kernel; the opinion-dependent $1/\rho(u)$ weight remains. L0 omits that weight, the integer-score distribution, and candidate conditioning. Mesh refinement leaves these structural approximations unchanged.

\subsubsection{Conditional laws and finite-list moments}
\label{sec:supp-closure}
\label{sec:supp-finite-list}

\begin{figure*}[tp]
  \centering
  \includegraphics[width=\textwidth]{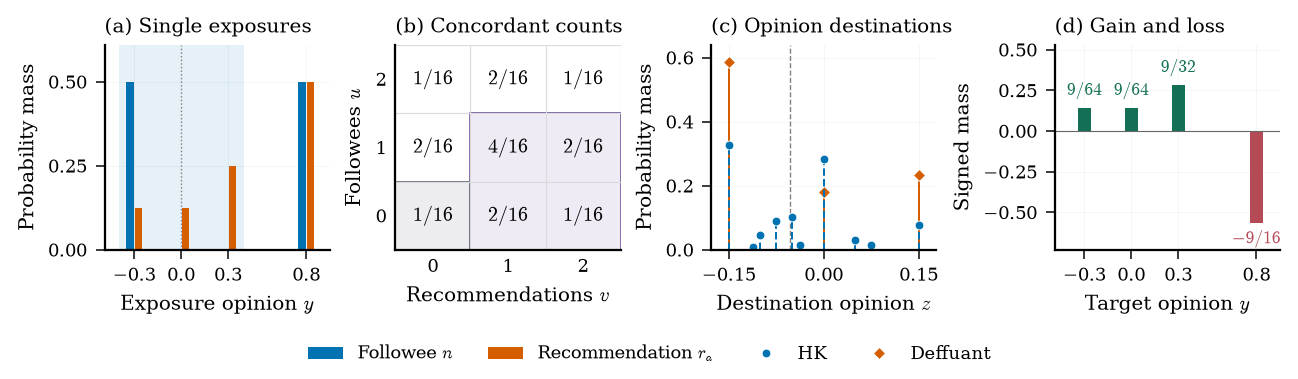}
  \caption{Finite-list kernels at one old state with Random recommendation, $x=0$, $\epsilon=0.4$, $\alpha_{\rm s}=0.5$, and $k_{\rm N}=k_{\rm R}=2$. (a) Single-exposure laws with the confidence interval shaded. (b) Count-pair weights $\omega_{uv,a}$ with the empty concordant list in gray and eligible replacements in light purple. (c) HK and Deffuant destination laws, with common mean $-27/512$ marked by the dashed line. (d) Signed replacement mass per source, $h_a(g_a-\ell)$, before multiplication by $q_{\rm s}$. Gains are green and losses red.}
  \label{fig:supp-finite-list-example}
\end{figure*}

Fix $x,Z$ and use the count events $A_{uv}$ from the main text. For source $\eta$, $C_\eta = \sum_{j=1}^{k_\eta}H_\epsilon(x,Y_{\eta,j})$ is a sum of independent Bernoulli variables with success probability $p_\eta(x)$. There are $\binom{k_\eta}{u}$ patterns with $u$ successes, each of probability $p_\eta^u(1 - p_\eta)^{k_\eta-u}$. Independence between the two sources in Eq.~\eqref{eq:exposure-law-closure} therefore gives
\begin{equation}
  \begin{aligned}
    \omega_{uv,a}(x) = {} & \binom{k_{\rm N}}u p_{\rm N}^u(1 - p_{\rm N})^{k_{\rm N}-u}                \\
                          & \times\binom{k_{\rm R}}v p_{{\rm R},a}^v(1 - p_{{\rm R},a})^{k_{\rm R}-v}.
  \end{aligned}
  \label{eq:supp-count}
\end{equation}
In particular, $\omega_{00,a} = (1 - p_{\rm N})^{k_{\rm N}}(1 - p_{{\rm R},a})^{k_{\rm R}}$ retains the no-update event. Figure~\ref{fig:supp-finite-list-example} shows how the count pairs enter the opinion kernel and rewiring eligibility for the same exposure law. In panel (b), the gray cell is the empty concordant list $(u,v)=(0,0)$; the light purple block has $u<k_{\rm N}$ and $v>0$, providing a discordant followee and a concordant recommendation. The remaining count pairs are ineligible for replacement.

The destination kernel averages the fixed-list law under the closed exposure law:
\begin{equation}
  K_{\chi,a}(dz\mid x;Z)
  =\int R_\chi(dz\mid x,\mathcal L)\mathcal Q_a[Z](d\mathcal L\mid x).
  \label{eq:list-averaged-destination}
\end{equation}
Partitioning lists by $A_{uv}$ and applying total expectation gives
\begin{equation}
  K_{\chi,a}(dz\mid x;Z)
  =\sum_{u,v}\omega_{uv,a}(x)
    \mathbb E_{\mathcal Q}[R_\chi\mid A_{uv}](dz),
  \label{eq:count-conditioned-destination}
\end{equation}
with $0\le u\le k_{\rm N}$ and $0\le v\le k_{\rm R}$. The random concordant count normalizes $R_\chi$ before this average is taken.

For a source with $p_\eta > 0$, its concordant conditional law and second displacement moment are
\begin{equation}
  \begin{aligned}
    \kappa_\eta^c(dy \mid x) & = \frac{H_\epsilon(x,y)\kappa_\eta(dy \mid x)}{p_\eta(x)}, \\
    s_\eta(x)                & = \int(y - x)^2\kappa_\eta^c(dy \mid x).
  \end{aligned}
  \label{eq:supp-concordant-second-moment}
\end{equation}
The first moment is $m_\eta$ from Eq.~\eqref{eq:channel-moments}; moments are zero on inactive sources. For a positive-weight count event and any bounded list observable $F$, conditioning means
\begin{equation}
  \begin{aligned}
    & \mathbb E_{\mathcal Q}[F(\mathcal L) \mid A_{uv}]                                               \\
    & \quad = \frac{\int_{A_{uv}}F(\mathcal L)\mathcal Q_a[Z](d\mathcal L \mid x)}{\omega_{uv,a}(x)}.
  \end{aligned}
  \label{eq:supp-conditional-list-average}
\end{equation}
For each pattern of concordant positions, conditioning normalizes the retained one-item laws to $\kappa_\eta^c$. Patterns with the same counts give the same retained-opinion laws, so summing over positions leaves $u$ independent concordant followee items and $v$ independent concordant recommendation items. Their displacement laws are
\begin{equation}
  \mu_\eta(d\delta \mid x)
  := \int\delta_{y-x}(d\delta)\kappa_\eta^c(dy \mid x).
  \label{eq:supp-concordant-displacement-law}
\end{equation}
Conditional laws are needed only for sources with positive count; impossible count events contribute zero.

For $C = u + v > 0$, let $D_{{\rm N},r}$ and $D_{{\rm R},s}$ be independent draws from $\mu_{\rm N}$ and $\mu_{{\rm R},a}$. The HK rule in Eq.~\eqref{eq:list-conditioned-destination} uses
\begin{equation}
  \Delta^H_{uv} = \frac{\sum_{r=1}^uD_{{\rm N},r} + \sum_{r=1}^vD_{{\rm R},r}}{u + v}.
  \label{eq:supp-hk-finite-list}
\end{equation}
Its full conditional law is obtained by averaging the Dirac mass at this mean over the independent displacements:
\begin{equation}
  \begin{aligned}
    & \Lambda^H_{uv,a}(d\delta \mid x)                                                                    \\
    & \quad = \int\delta_{(\sum_{r=1}^u s_r+\sum_{j=1}^v t_j)/C}(d\delta)                                 \\
    & \qquad\quad \times \prod_{r=1}^u\mu_{\rm N}(ds_r \mid x) \prod_{j=1}^v\mu_{{\rm R},a}(dt_j \mid x).
  \end{aligned}
  \label{eq:supp-hk-displacement-law}
\end{equation}
This is the convolution of the $C$ displacement laws followed by division of the summed displacement by $C$. For Deffuant, averaging each item mass uses $\int\delta_s(d\delta)\mu_\eta(ds \mid x) = \mu_\eta(d\delta \mid x)$. The $u$ followee terms and $v$ recommendation terms in Eq.~\eqref{eq:list-conditioned-destination} therefore give
\begin{equation}
  \begin{aligned}
    \Lambda^D_{uv,a}(d\delta \mid x) & = \frac u{u + v}\mu_{\rm N}(d\delta \mid x)            \\
                                     & \quad + \frac v{u + v}\mu_{{\rm R},a}(d\delta \mid x).
  \end{aligned}
  \label{eq:finite-deffuant-law}
\end{equation}
The conditional destination laws are their push-forwards under $z=x+\alpha_{\rm s}\delta$:
\begin{equation}
  \mathbb E_{\mathcal Q}[R_\chi\mid A_{uv}](dz)
  =\int\delta_{x+\alpha_{\rm s}\delta}(dz)\,
    \Lambda^\chi_{uv,a}(d\delta\mid x).
  \label{eq:count-conditioned-displacement}
\end{equation}
Zero-count factors and terms are omitted; set $\Lambda^H_{00,a} = \Lambda^D_{00,a} = \delta_0$. To recover destinations, test these displacement laws with $f(\delta) = \boldsymbol1_B(x + \alpha_{\rm s}\delta)$ for any measurable $B \subseteq \Omega$. For HK this integrates $\boldsymbol1_B(x + \alpha_{\rm s}\Delta^H_{uv})$ over the conditional lists; for Deffuant it averages $\boldsymbol1_B(x + \alpha_{\rm s}\delta_j)$ over the list and uniform item choice. These are exactly the two conditional averages of $R_\chi(B \mid x,\mathcal L)$, proving Eq.~\eqref{eq:count-conditioned-displacement}. Weighting them by Eq.~\eqref{eq:supp-count} recovers Eq.~\eqref{eq:finite-exposure-kernel}.

Independence makes the HK sum's mean and variance additive; division by $u + v$ gives
\begin{equation}
  \begin{aligned}
    \bar m_{uv,a}   & = \frac{u m_{\rm N} + v m_{{\rm R},a}}{u + v},                                       \\
    \sigma^2_{uv,a} & = \frac{u(s_{\rm N} - m_{\rm N}^2) + v(s_{{\rm R},a} - m_{{\rm R},a}^2)}{(u + v)^2}.
  \end{aligned}
  \label{eq:supp-hk-conditional-variance}
\end{equation}
Deffuant has the same conditional mean $\bar m_{uv,a}$, giving Eq.~\eqref{eq:finite-exposure-mean-displacement}. Their second raw moments are
\begin{equation}
  \begin{aligned}
    G_{H,a}(x) & = \sum_{u+v>0}\omega_{uv,a}(\sigma^2_{uv,a} + \bar m_{uv,a}^2),         \\
    G_{D,a}(x) & = \sum_{u+v>0}\omega_{uv,a}\frac{u s_{\rm N} + v s_{{\rm R},a}}{u + v}.
  \end{aligned}
  \label{eq:finite-exposure-second-moments}
\end{equation}
For a realized nonempty list $D_1,\ldots,D_C$, set $\overline D = C^{-1}\sum_jD_j$. HK has squared displacement $\overline D^2$, while uniform Deffuant selection has conditional second moment $C^{-1}\sum_jD_j^2$. Their difference is the within-list variance:
\begin{equation}
  \frac1C\sum_{j=1}^C D_j^2-\overline D^2
  =\frac1C\sum_{j=1}^C(D_j-\overline D)^2\ge0.
  \label{eq:list-second-moment-gap}
\end{equation}
Averaging over realized lists therefore gives
\begin{equation}
  \begin{aligned}
    & G_{D,a}(x) - G_{H,a}(x)                                                                                                   \\
    & \quad = \mathbb E\!\left[ \left. \boldsymbol1_{\{C>0\}}\frac1C \sum_{j=1}^C(D_j - \overline D)^2 \right|x \right] \geq 0.
  \end{aligned}
  \label{eq:same-list-second-moment-gap}
\end{equation}
The empty list contributes zero. This identity holds for any realized list; the count mixture evaluates its expectation under the exposure closure.

\subsubsection{Motion--rewiring closure}
\label{sec:supp-motion-rewiring-closure}

Under the closed exposure law, a source with opinion $x$ is eligible with probability $h_a(x)$. Conditional on eligibility and acceptance, the expected signed target increment is $g_a - \ell$. Multiplying by $q_{\rm s}$ and averaging over sources gives $q_{\rm s}\rho(dx)h_a(x)[g_a - \ell] = q_{\rm s}\mathcal J_a$. Only the two conditional marginals enter this mean; their joint gain--loss choice can remain dependent. A source-only test makes their difference zero, proving source-row conservation.

Receivers and targets selected for replacement can have endpoint transition laws different from those of an unconditioned pair. The measure map approximates these replacement-conditioned laws by the old-state product kernel $K^E_{\chi,a}$. Applying $\mathcal T$ to the expected signed increment gives Eq.~\eqref{eq:edge-channel-decomposition}. Conditional on the old opinions, this separates the replacement event from endpoint motion and omits shared-list correlations. The retained mixed term and the neglected correlation correction are both $O(q_{\rm s}\alpha_{\rm s})$ for smooth tests, by Sec.~\ref{sec:supp-channel-split}.

\subsection{Numerical implementation}
\label{sec:supp-numerical-implementation}
\subsubsection{Moving representation and destination laws}
\label{sec:supp-moving-state}
\label{sec:supp-moving-kernel}
\label{sec:supp-hk-normal}

Partition $\Omega$ into $B$ physical cells $C_b$ of width $\Delta x=2/B$. After each opportunity, retain at most two moving supports per cell, representing
\begin{equation}
  \rho=\sum_i m_i\delta_{x_i},\qquad
  E=\sum_{i,j}E_{ij}\delta_{x_i}\otimes\delta_{x_j},
  \label{eq:supp-moving-state}
\end{equation}
where $m_i,E_{ij}\geq0$, $\sum_i m_i=1$, and $E\boldsymbol1=\bar k m$. Confidence uses $H_{ij}=\boldsymbol1_{\{|x_i-x_j|\leq\epsilon\}}$. Followee and recommendation probabilities are $n_{ij}=E_{ij}/(\bar k m_i)$ and $r_{a,ij}\propto m_jw_a(x_i,x_j)$, with the zero-row conventions of Sec.~\ref{sec:pair-kernel}.

The L0 structural proxy pools followee probabilities over physical cells:
\begin{equation}
  P_{ib}=\sum_{j:x_j\in C_b}n_{ij},\qquad
  S^{(B)}_{ij}=\frac1{\Delta x}\sum_bP_{ib}P_{jb}.
  \label{eq:supp-moving-structure}
\end{equation}
This overlap of piecewise constant densities gives $r_{a,ij}\propto m_j[S^{(B)}_{ij}]^\zeta$; the common $1/\Delta x$ factor cancels. The cells therefore set the structural regularization scale.

For HK, approximate each nonempty count-conditioned law by a normal distribution with the moments of Eq.~\eqref{eq:supp-hk-conditional-variance}. Positive quadrature gives destination packets
\begin{equation}
  \begin{aligned}
    y_{i,uv\ell}&=\Pi_\Omega\!\left(x_i+\alpha_{\rm s}
      [\bar m_{uv,a}+\sigma_{uv,a}\eta_\ell]\right),\\
    p_{i,uv\ell}&=\omega_{uv,a}\vartheta_\ell,
  \end{aligned}
  \label{eq:supp-moving-hk-packets}
\end{equation}
where $\Pi_\Omega$ clips to the opinion domain. Quadrature with zero mean and unit variance matches the first two conditional moments before clipping.

Deffuant uses the atomic partner law of Eq.~\eqref{eq:finite-deffuant-law}. With $c_{{\rm N},i}=\sum_{u+v>0}\omega_{uv,a}u/(u+v)$ and $c_{{\rm R},i}=\sum_{u+v>0}\omega_{uv,a}v/(u+v)$, target $j$ supplies a packet at $x_i+\alpha_{\rm s}(x_j-x_i)$ with probability
\begin{equation}
  p_{ij}=H_{ij}\left(c_{{\rm N},i}\frac{n_{ij}}{p_{{\rm N},i}}
    +c_{{\rm R},i}\frac{r_{a,ij}}{p_{{\rm R},a,i}}\right).
  \label{eq:supp-moving-dd-packets}
\end{equation}
Terms with zero denominators are omitted. Both rules retain the empty-list atom $\omega_{00,a}\delta_{x_i}$; Deffuant needs no normal quadrature.

\subsubsection{Two-support moment compression}
\label{sec:supp-moving-compression}

A packet $(y_{i\ell},p_{i\ell})$ carries node mass $m_ip_{i\ell}$. Within each cell $[L,R]$, let the pooled mass, mean, and variance be $M,\mu,V$. Averaging $(y-L)(R-y)\geq0$ gives $V\leq(\mu-L)(R-\mu)$. For $V>0$, define
\begin{equation}
  \begin{aligned}
    \gamma&=\sqrt{\frac{V}{(\mu-L)(R-\mu)}},\\
    z_-&=\mu-\gamma(\mu-L),&z_+&=\mu+\gamma(R-\mu),\\
    \lambda_-&=\frac{R-\mu}{R-L},&\lambda_+&=\frac{\mu-L}{R-L}.
  \end{aligned}
  \label{eq:supp-moving-two-support-rule}
\end{equation}
Both positions remain in the cell because $0\leq\gamma\leq1$. The measure $M\lambda_-\delta_{z_-}+M\lambda_+\delta_{z_+}$ has mass $M$, mean $\mu$, and variance $\gamma^2(\mu-L)(R-\mu)=V$. Thus it preserves the cell's raw moments of orders zero, one, and two. Zero variance gives one support at $\mu$; clouds with at most two distinct positions are retained directly.

Allocate the lowest packets to the lower support until its prescribed mass ($M\lambda_-$ in Eq.~\eqref{eq:supp-moving-two-support-rule}) is filled, then assign the rest to the upper support. Split equal-position packets by a common fraction at the cut. Each source's assigned conditional probabilities form a nonnegative, row-stochastic matrix $T$, whose columns index the new supports.

\subsubsection{Common transport and conservation}
\label{sec:supp-moving-transport}
\label{sec:supp-kernel-substitution}
\label{sec:supp-measure-invariants}

Evaluate $T$ and $J_{ij}=m_i h_{a,i}(g_{a,ij}-\ell_{ij})$ from the old state. For $d_i>0$, replacement retains the fraction $1-q_{\rm s}h_{a,i}/(k_{\rm N}d_i)$ of each discordant edge. The bound
\begin{equation}
  0\leq h_{a,i}\leq1-(1-d_i)^{k_{\rm N}}\leq k_{\rm N}d_i
  \label{eq:supp-measure-eligibility-bound}
\end{equation}
ensures positivity for $q_{\rm s}\leq1$; inactive rows contribute zero. Since $J\boldsymbol1=0$, common transport
\begin{equation}
  m^+=T^\top m,\qquad E^+=T^\top(E+q_{\rm s}J)T.
  \label{eq:supp-moving-positive-step}
\end{equation}
preserves total masses and $E^+\boldsymbol1=\bar kT^\top m=\bar k m^+$. Each opportunity spans $\Delta t$, with $\alpha_{\rm s}=\alpha\Delta t$ and $q_{\rm s}=q\Delta t$ set independently.

\subsubsection{Fixed-grid and moving-support tradeoffs}
\label{sec:supp-fixed-measure}

The fixed-grid method stores $\rho_i=\rho(C_i)$ and $E_{ij}=E(C_i\times C_j)$ at fixed centers. Linear hat deposition gives a row-stochastic transition $\widehat T$ and updates $\rho^+=\widehat T^\top\rho$, $E^+=\widehat T^\top(E+q_{\rm s}J)\widehat T$, preserving positivity and source rows. Its fixed geometry reduces cost, but deposition of an interior destination $z\in[x_j,x_{j+1}]$ adds variance
\begin{equation}
  V_{\rm dep}(z)=\theta(1-\theta)\Delta x^2,\qquad
  \theta=\frac{z-x_j}{\Delta x}.
  \label{eq:supp-deposition-variance}
\end{equation}
It preserves the mean, yet a deterministic displacement $v\Delta t$ from a grid center with $|v|\Delta t\ll\Delta x$ produces leading numerical diffusion $|v|\Delta x/2$ per unit time. Repeated deposition broadens narrow clusters and ties their representation to grid centers.

Moving supports retain subcell locations and aggregate cell moments. Compression can still change source-conditioned moments, within-cell shape, and the edge joint law. HK also retains the normal approximation, whose tails can exceed the bounded finite-list support. Refinement must assess these errors and account for the $B$-dependent L0 regularization. At equal $B$, tracking up to twice as many supports and compressing packets each step increases work and storage; HK count-conditioned quadrature adds to this cost.

\subsubsection{Implementation details}
\label{sec:supp-moving-protocol}
\texttt{smp-kinetic} provides \texttt{measure} and \texttt{measure\_moving}. Fixed-grid confidence uses centers or cell averages; the moving version uses \texttt{moving\_moment\_v1}, \texttt{actual\_support} confidence, and \texttt{histogram\_l0} overlap. We use $B=241$, capacity $S=2B=482$, and 33 equally weighted midpoint normal quantiles, centered and rescaled to unit variance. Uniform initialization uses two Gauss--Legendre positions per cell, masses $1/(2B)$, and $E_{ij}=\bar k m_im_j$. Empirical initialization supplies both measures and jointly compresses states exceeding $2B$ atoms.

Energies use actual positions; output histograms do not feed back into evolution. State--energy stopping includes support movement and measures checkpoint changes per opportunity. Quadrature and work buffers are reused; each source's exposure fields serve both packets and rewiring. Geometry caches are refreshed when positions change. Centered compensated sums and scaled positive products limit cancellation and underflow. Normalization, clipping, moment and conservation residuals, and round-off corrections are recorded separately. Moving transport uses no positive-mass pruning.

\subsection{Effective rates and time scaling}
\label{sec:supp-relative-rates}
\label{sec:supp-parameter-scaling}

\subsubsection{Finite-list removal without rate approximations}
\label{sec:supp-edge-removal}

Write
\[
  \begin{aligned}
    A_{{\rm R},a}&=1-(1-p_{{\rm R},a})^{k_{\rm R}},\\
    A_{\rm N}&=1-(1-d)^{k_{\rm N}},\qquad
    h_a=A_{\rm N}A_{{\rm R},a}.
  \end{aligned}
\]
Both factors are retained exactly under the independent-list closure. On an occupied source row, the pre-transport replacement increment is
\begin{equation}
  n^{\rm rw}(dy\mid x)-n(dy\mid x)
  =\frac{q\Delta t}{k_{\rm N}}h_a(x)
    [g_a(dy\mid x)-\ell(dy\mid x)].
\end{equation}
The gained law has no discordant mass and the lost law has unit discordant mass. Integrating over discordant targets therefore gives Eq.~\eqref{eq:frozen-discordance-clock} when opinions are frozen. This identity does not require small $q_{\rm s}$ or time-independent recommendation concordance. With moving endpoints it describes the replacement contribution before transport, rather than the full change in discordance.

Dividing the loss mass by $\Delta t$ gives $qh_a/k_{\rm N}$ averaged over all existing edges, and $qh_a/(k_{\rm N}d)$ among discordant edges for $d>0$. For $\alpha>0$, the corresponding rates per unit $\tau$ are $rh_a/k_{\rm N}$ and $rh_a/(k_{\rm N}d)$. Set $u=(1-d)^{k_{\rm N}}$ and $v=(1-p_{{\rm R},a})^{k_{\rm R}}$. For $r>0$, the relative deficit from the saturated row-average rate is exactly
\[
  1-h_a=u+v-uv\leq u+v.
\]
Consequently, $r/k_{\rm N}$ approximates the row-average removal rate when both no-eligible-item probabilities are small. This condition is distinct from a small physical update. In the opposite, dilute-discordance regime,
\[
  1-(1-d)^{k_{\rm N}}
  =k_{\rm N}d+O(k_{\rm N}(k_{\rm N}-1)d^2),
\]
so the row-average rate is $rA_{{\rm R},a}d$ to leading order, whereas the conditional discordant-edge rate is $rA_{{\rm R},a}$. At fixed $A_{{\rm R},a}$, the frozen recursion becomes
\[
  d_{n+1}-d_n\simeq-q_{\rm s}A_{{\rm R},a}d_n.
\]
Its differential approximation $\partial_t d\simeq-qA_{{\rm R},a}d$ additionally requires a small step probability $q_{\rm s}A_{{\rm R},a}$.

\begin{figure*}[tp]
  \centering
  \includegraphics[width=.93\textwidth]{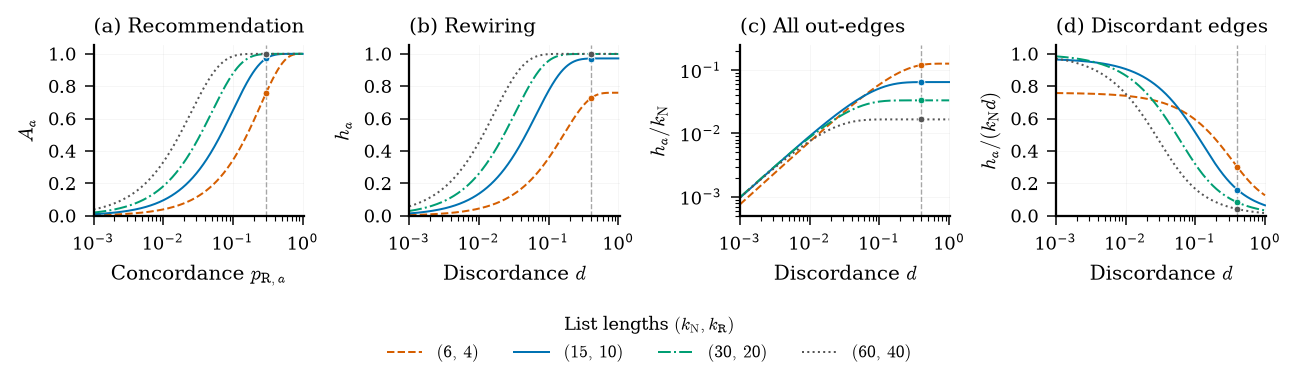}\par\smallskip
  \includegraphics[width=.93\textwidth]{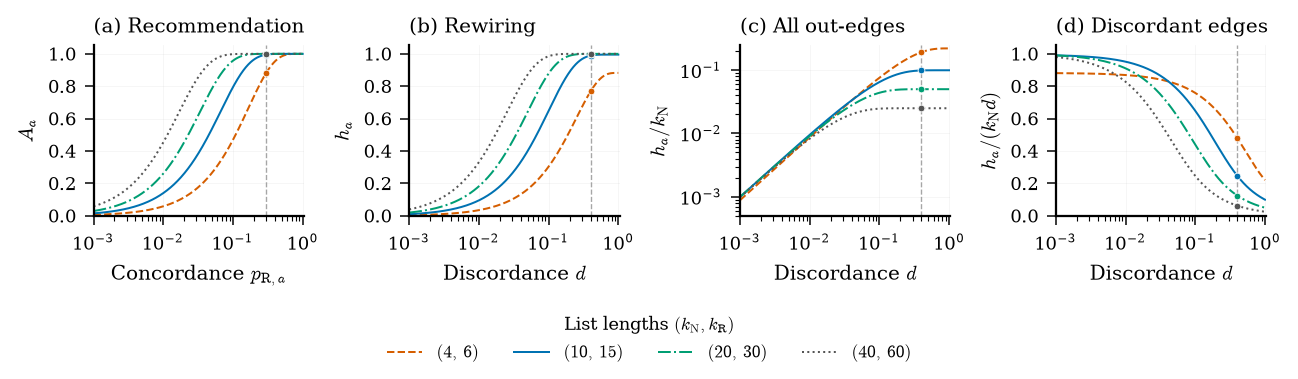}
  \caption{Replacement eligibility and removal coefficients for followee-to-recommendation list ratios $3{:}2$ (top) and $2{:}3$ (bottom). Matching colors pair lists of the same total length. (a) Recommendation eligibility $A_{{\rm R},a}$. (b) Replacement eligibility $h_a$. (c,d) Divide $h_a$ by $k_{\rm N}$ for all edges and by $k_{\rm N}d$ for discordant edges. Multiply these coefficients by $r$ for rates per unit $\tau$. Panels (b)--(d) use $p_{{\rm R},a}=0.3$. The guides and dots mark $p_{{\rm R},a}=0.3$ in (a) and $d=0.4$ elsewhere.}
  \label{fig:supp-list-length-removal}
\end{figure*}

Figure~\ref{fig:supp-list-length-removal} separates these effects across finite exposure budgets. At fixed $d$ and $p_{{\rm R},a}$, longer lists increase eligibility, but the row-average removal coefficient also contains $1/k_{\rm N}$. The $3{:}2$ allocation includes the main-text baseline $(k_{\rm N},k_{\rm R})=(15,10)$; the $2{:}3$ allocation changes the balance of followee and recommendation exposure at matched total lengths. Thus equal $r$ or $r/k_{\rm N}$ generally does not match replacement and opinion motion across budgets. The two allocations illustrate the constitutive rates, without implying that the full coupled response is determined by eligibility alone.

\subsubsection{Leading small-update evolution}

Let $\alpha>0$, exclude independent background diffusion as in the main model, and hold the recommendation rule, confidence radius, list lengths, and initial state fixed. At fixed $r=q/\alpha$, decreasing $\alpha_{\rm s}=\alpha\Delta t$ also decreases $q_{\rm s}=r\alpha_{\rm s}$. One opportunity advances scaled time by $\Delta\tau=\alpha_{\rm s}$.

For the exact finite-list kernel, concordant displacements obey $|\delta|\leq\epsilon$. Taylor expansion against smooth tests with bounded derivatives defines $\mathcal A_a=(\mathcal A_{\rho,a},\mathcal A_{E,a})$ through
\begin{equation}
  \begin{aligned}
    \langle\varphi,\mathcal A_{\rho,a}\rangle
      &=\int\varphi'(x)\bar\delta_a(x)\rho(dx),\\
    \langle\psi,\mathcal A_{E,a}\rangle
      &=\iint\!\left[
          \partial_x\psi\,\bar\delta_a(x)
         +\partial_y\psi\,\bar\delta_a(y)\right]E(dx,dy).
  \end{aligned}
  \label{eq:supp-scaling-transport}
\end{equation}
The full edge increment is
\begin{equation}
  \begin{aligned}
    E^+-E={}&(\mathcal T_{\alpha_{\rm s}}-I)E
      +r\alpha_{\rm s}\mathcal J_a\\
      &+r\alpha_{\rm s}
        (\mathcal T_{\alpha_{\rm s}}-I)\mathcal J_a.
  \end{aligned}
  \label{eq:supp-scaling-edge-map}
\end{equation}
The last term is the transported replacement increment. Its weak size is $O(r\alpha_{\rm s}^2)$ per step at fixed lengths. The second-order old-edge transport also contributes $O(\alpha_{\rm s}^2)$, through the diagonal raw moments and synchronous endpoint mixed moment. Dividing by $\alpha_{\rm s}$ yields
\begin{equation}
  \begin{aligned}
    \frac{\rho^+-\rho}{\alpha_{\rm s}}
      &=\mathcal A_{\rho,a}+O_r(\alpha_{\rm s}),\\
    \frac{E^+-E}{\alpha_{\rm s}}
      &=\mathcal A_{E,a}
        +r\mathcal J_a+O_r(\alpha_{\rm s}).
  \end{aligned}
  \label{eq:supp-scaling-finite-defect}
\end{equation}
With $\mathcal B_a=(0,\mathcal J_a)$, this frozen-state weak expansion gives Eq.~\eqref{eq:parameter-time-rescaling}. Trajectory error bounds additionally require regularity and stability. The full eligibility factor $h_a$ remains in $\mathcal J_a$. HK and Deffuant share the first-order transport and differ in finite-step moment terms. An independent background-diffusion extension introduces an additional rate divided by $\alpha$, as defined in Sec.~\ref{sec:drift-density}.

The expansion precedes the HK normal representation and spatial compression. Refining numerical substeps at a fixed physical opportunity interval does not remove physical finite-step corrections; spatial representation errors can also obscure decreasing-update behavior.

\subsubsection{Personalization and displacement dilution}

Suppose the recommendation law is supported within $\tau_{\rm R}<\epsilon$ of the receiver and has nonzero normalization. Then $p_{{\rm R},a}=1$ and $|m_{{\rm R},a}|\leq\tau_{\rm R}$. For recommendations exactly at $x$, $m_{{\rm R},a}=0$, so
\begin{equation}
  \bar\delta_a(x)=m_{\rm N}(x)
    \mathbb E\!\left[
      \frac{C_{\rm N}}{C_{\rm N}+k_{\rm R}}\middle|x\right],
  \qquad k_{\rm R}>0.
  \label{eq:personalized-exposure-dilution}
\end{equation}
At the same state, $h_a=1-(1-d)^{k_{\rm N}}$, independent of the positive recommendation count. The followee displacement weight decreases as $k_{\rm R}$ grows and satisfies
\begin{equation}
  0\leq\mathbb E\!\left[
    \frac{C_{\rm N}}{C_{\rm N}+k_{\rm R}}\middle|x\right]
    \leq\Pr(C_{\rm N}>0\mid x).
  \label{eq:supp-personalized-drift-bound}
\end{equation}
The upper bound is the followee-only update weight at the same neighbor law. This gives displacement dilution without loss of replacement eligibility.

\subsection{Energy identities and relaxation measures}
\label{sec:supp-energy-theory}
\label{sec:supp-interaction-energy}

\subsubsection{Energy scale and population variational derivative}

For dimensionless opinions with reciprocal bounded-confidence attraction, the negative potential gradient is proportional to the opinion gap inside the confidence radius and vanishes outside. Choosing zero pair energy at equal opinions gives
\begin{equation}
  W_\epsilon(z)
  = \mathcal E_\star\int_0^{|z|}s\boldsymbol1_{\{s<\epsilon\}}\,ds
  = \frac{\mathcal E_\star}{2}\min\{z^2,\epsilon^2\}.
\end{equation}
Thus $w_\epsilon(z) = \tfrac12\min\{z^2,\epsilon^2\}$ is quadratic within confidence and flat beyond it: the cutoff removes attraction, while the potential remains at its plateau. For dimensionless opinions, $\mathcal E_\star$ supplies energy units to $\mathcal U$ and $\Phi$ in Sec.~\ref{sec:interaction-energy}. An opinion coordinate with units $[X]$ would instead require a stiffness with units energy$/ [X]^2$. The velocity law determines the product of stiffness and mobility, leaving the energy calibration external to the model.

For a finite signed perturbation $\eta$, expand both factors of $\rho + s\eta$ in the population energy. The two terms linear in $s$ are equal by symmetry of $W_\epsilon$, giving
\begin{equation}
  \begin{aligned}
    \mathcal U_\rho[\rho+s\eta] - \mathcal U_\rho[\rho] = {} & s\int\Phi_\rho(x)\eta(dx)                              \\
                                                             & +\frac{s^2}{2}\iint W_\epsilon(x - y)\eta(dx)\eta(dy).
  \end{aligned}
  \label{eq:supp-population-energy-perturbation}
\end{equation}
Dividing by $s$ and taking $s \to 0$ yields
\begin{equation}
  \left. \frac d{ds}\mathcal U_\rho[\rho+s\eta] \right|_{s=0}
  = \int\Phi_\rho(x)\eta(dx).
  \label{eq:supp-population-energy-expansion}
\end{equation}
Thus $\Phi_\rho = \delta\mathcal U_\rho/\delta\rho$ and $\int\Phi_\rho\,d\rho = 2\mathcal U_\rho$.

The energy gradient has the almost-everywhere identity
\begin{equation}
  -\partial_x\Phi_\rho(x)
  = \mathcal E_\star\int_{|x-y|<\epsilon}(y - x)\rho(dy).
  \label{eq:supp-population-energy-gradient}
\end{equation}
It coincides, up to mobility and the energy scale, with an unnormalized reciprocal bounded-confidence drift. Directed neighbors, recommendation, random concordant counts, and empty lists modify its relation to the finite-list mean drift $\alpha\bar\delta_a$.

\subsubsection{Directed-edge normalization and rewiring budget}

By Eq.~\eqref{eq:neighbor-disintegration}, $n(dy\mid x)$ is the target law conditional on the source under $e$. The corresponding conditional and total expectations give $\Phi_E$ and $\mathcal U_E$; linearity gives
\begin{equation}
  \mathcal U_E = \int\Phi_E\,d\rho,\qquad
  \frac{\delta\mathcal U_E}{\delta E(x,y)}
  = \frac1{\bar k}W_\epsilon(x - y).
  \label{eq:edge-energy-identities}
\end{equation}
Population energy counts symmetric pairs once, whereas edge energy samples each directed edge once. This explains $\mathcal U_E = 2\mathcal U_\rho$ under random mixing.

For replacement at frozen opinions, lost edges have energy $\mathcal E_\star\epsilon^2/2$ and concordant gains have at most that energy. Define on eligible rows
\begin{equation}
  \begin{aligned}
    \delta W_a(x) & = \frac{\mathcal E_\star\epsilon^2}{2} - \langle W_\epsilon(x - \cdot)\rangle_{g_a} \geq 0, \\
    R_{E,a}(Z)    & = \frac1{\bar k}\int h_a(x)\delta W_a(x)\rho(dx) \geq 0.
  \end{aligned}
  \label{eq:supp-rewiring-energy-budget}
\end{equation}
Linearity of $\mathcal U_E$ gives $\mathcal U_E[E_n^{\rm rw}] - \mathcal U_E[E_n] = -\Delta t\,qR_{E,a}$, proving Eq.~\eqref{eq:rewiring-energy-dissipation}. For $\alpha>0$, the direct contribution per unit $\tau$ is $-rR_{E,a}$: the row-average removal rate from Sec.~\ref{sec:supp-edge-removal} weights the mean energy drop $\delta W_a$.

On occupied source rows, pure rewiring preserves $\rho$. Let $\Phi_E^{\rm rw}$ be the landscape evaluated from $E^{\rm rw}$ at this unchanged source measure. Its defining conditional average is linear in the target law, so
\begin{equation}
  \frac{\Phi_E^{\rm rw}(x) - \Phi_E(x)}{\Delta t}
  = -\frac q{\bar k}h_a(x)\delta W_a(x) \leq 0.
  \label{eq:supp-local-rewiring-energy}
\end{equation}
Thus rewiring at frozen opinions decreases or preserves both the source-conditioned landscape and mean edge energy. If the gain law is supported within $\tau_{\rm R} < \epsilon$, then
\begin{equation}
  \frac{\mathcal E_\star}{2}(\epsilon^2 - \tau_{\rm R}^2)
  \leq \delta W_a(x) \leq \frac{\mathcal E_\star\epsilon^2}{2}
  \label{eq:supp-personalized-gain-energy-bound}
\end{equation}
on eligible rows. The energy loss per accepted replacement is bounded below even when recommended displacement is small.

\subsubsection{Discrete energies and landscapes}

For the moving-support state of Sec.~\ref{sec:closed-computation}, write
\begin{equation}
  \rho_i=m_i,\qquad W_{ij}=W_\epsilon(x_i-x_j),
  \label{eq:supp-energy-cell-masses}
\end{equation}
using actual support positions and their edge masses. The conserved masses satisfy
\begin{equation}
  \sum_i\rho_i = 1,
  \qquad\sum_{ij}E_{ij} = \bar k,
  \qquad\sum_jE_{ij} = \bar k\rho_i.
  \label{eq:supp-invariants}
\end{equation}
Substituting these atomic measures into the energy and landscape definitions gives
\begin{align}
  \Phi_{\rho,i} & = \sum_jW_{ij}\rho_j,                      & \mathcal U_{\rho,h} & = \frac12\sum_i\rho_i\Phi_{\rho,i}, \label{eq:supp-discrete-population-energy}                       \\
  \Phi_{E,i}    & = \frac{\sum_jW_{ij}E_{ij}}{\bar k\rho_i}, & \mathcal U_{E,h}    & = \frac1{\bar k}\sum_{ij}W_{ij}E_{ij} = \sum_i\rho_i\Phi_{E,i}. \label{eq:supp-discrete-edge-energy}
\end{align}
The subscript $h$ denotes the numerical representation. These sums evaluate its energies directly, without observation binning or additional $\Delta x$ factors. The first expression for $\Phi_{E,i}$ is evaluated only for $\rho_i > 0$; values assigned to zero-mass rows leave all $\rho_i$-weighted energies unchanged. The same formulas apply to fixed-grid cell masses, with $x_i$ then denoting the cell centers.

The support-pair contribution to the mean directed-edge energy is
\begin{equation}
  \mathsf e^E_{ij} = \frac1{\bar k}W_{ij}E_{ij},
  \qquad
  \sum_j\mathsf e^E_{ij} = \rho_i\Phi_{E,i},
  \qquad
  \sum_{ij}\mathsf e^E_{ij} = \mathcal U_{E,h}.
  \label{eq:supp-cellwise-edge-energy}
\end{equation}

\subsubsection{Finite-increment budgets of the measure map}
\label{sec:supp-energy-measure-increments}

At the frozen old state, write $K_n = K_{\chi,a}(\cdot \mid \cdot;Z_n)$ and $\mathcal R_{a,n} = \mathcal R_a[Z_n]$. Define the dual product-transport operator by
\begin{equation}
  (\mathcal P_n\psi)(x,y) = \iint\psi(z,w)
  K_n(dz \mid x)K_n(dw \mid y).
  \label{eq:supp-dual-energy-transport}
\end{equation}
It obeys $\langle\psi,\mathcal T[Z_n]M\rangle = \langle\mathcal P_n\psi,M\rangle$. Here $K_n$ may be the exact list kernel or its normalized numerical representation, provided that the same choice transports nodes and endpoints. The product $\rho_{n+1} \otimes \rho_{n+1}$ is the push-forward of $\rho_n \otimes \rho_n$ by $K_n \otimes K_n$, while $E_{n+1}$ is the same push-forward of $E_n + \Delta t\,\mathcal R_{a,n}$. Applying these two statements to $W_\epsilon$ gives, with no independent background diffusion,
\begin{align}
  \mathcal U_\rho[\rho_{n+1}] - \mathcal U_\rho[\rho_n] & = \frac12\langle(\mathcal P_n - I)W_\epsilon, \rho_n \otimes \rho_n\rangle, \label{eq:supp-measure-node-energy-increment}            \\
  \mathcal U_E[E_{n+1}] - \mathcal U_E[E_n]             & = \frac1{\bar k}\langle(\mathcal P_n - I)W_\epsilon,E_n\rangle\notag                                                                 \\
                                                        & \quad + \frac{\Delta t}{\bar k} \langle\mathcal P_nW_\epsilon,\mathcal R_{a,n}\rangle. \label{eq:supp-measure-edge-energy-increment}
\end{align}
The second term splits into the nonpositive pre-transport rewiring budget $-\Delta t\,qR_{E,a}$ and the transport correction $\Delta t\bar k^{-1}\langle(\mathcal P_n - I)W_\epsilon, \mathcal R_{a,n}\rangle$. Endpoint transport can reverse the sign of the total finite-step energy change. A separate background-diffusion step adds its own energy increment. These finite-increment identities apply to the measure map for nonsmooth $W_\epsilon$.

\subsubsection{Endpoint marginals and the energy reference}

The population-mixing excess is
\begin{equation}
  \begin{aligned}
    \Delta\Phi_{\rm top}(x)    & = \Phi_E(x) - \Phi_\rho(x),                                          \\
    \Delta\mathcal U_{\rm top} & = \mathcal U_E - 2\mathcal U_\rho = \int\Delta\Phi_{\rm top}\,d\rho.
  \end{aligned}
  \label{eq:topological-energy-excess}
\end{equation}
The target marginal $\rho_{\rm in}$ can differ from the source marginal $\rho$. A reference preserving both endpoint marginals is
\begin{equation}
  \mathcal U_{\rm ref} = \iint W_\epsilon(x - y)\rho(dx)\rho_{\rm in}(dy).
  \label{eq:edge-marginal-energy-reference}
\end{equation}
Consequently,
\begin{equation}
  \mathcal U_E - 2\mathcal U_\rho
  = (\mathcal U_E - \mathcal U_{\rm ref})
  + (\mathcal U_{\rm ref} - 2\mathcal U_\rho).
  \label{eq:supp-energy-reference-decomposition}
\end{equation}
The first difference measures departure from independent pairing at the actual endpoint marginals; the second captures target-degree bias. The original excess combines both.

For the measure map with $q = 0$ and $E_0 = \bar k\rho_0 \otimes \rho_0$, common endpoint transport preserves the product form $E_n = \bar k\rho_n \otimes \rho_n$. The same is true of independent background diffusion. Hence $\mathcal U_E = 2\mathcal U_\rho$ and, when the drops are nonzero and $c_E = 2c_\rho$, $S_E(t;c_E) = S_\rho(t;c_\rho)$.

\subsubsection{Separated-cluster states and energy resolution}

The measure map admits a stationary family: for two or more opinions $x_j\in\Omega$ separated by more than $\epsilon$ and positive masses $m_j$,
\begin{equation}
  \begin{aligned}
    \rho &=\sum_jm_j\delta_{x_j},\qquad \sum_jm_j=1,\\
    E &=\bar k\sum_jm_j\delta_{x_j}\otimes\delta_{x_j}.
  \end{aligned}
  \label{eq:collective-segregated-state}
\end{equation}
All edges join identical opinions and all between-cluster gaps exceed $\epsilon$. With no independent background diffusion and a well-defined population-supported recommendation law, accepted displacements and replacement eligibility vanish, making the state stationary across $r$. Its observables are
\begin{equation}
  \begin{aligned}
    \mathcal U_E &=0,\qquad H_E=1,\\
    \mathcal U_\rho
    &=\frac{\mathcal E_\star\epsilon^2}{4}
      \left(1-\sum_jm_j^2\right).
  \end{aligned}
  \label{eq:supp-collective-state-observables}
\end{equation}
The population energy depends on cluster masses but not on further separation. A density-overlap structural score at these singular measures needs a specified regularization.

\subsubsection{Integrated energy-relaxation times and scaled time}
\label{sec:supp-integrated-time}

The integrated energy-relaxation time is defined in Eq.~\eqref{eq:energy-survival-normalization}. For an absolutely continuous nonincreasing $S$ with $S(0) = 1$, $S(\infty) = 0$, and finite integral, $-S'$ is a release-weight distribution. On a finite interval,
\begin{equation}
  \int_0^T t[-S'(t)]\,dt
  = \int_0^T S(t)\,dt - TS(T).
  \label{eq:supp-mean-integration-parts}
\end{equation}
Integrability and monotonicity imply $TS(T) \to 0$, giving the release-weighted mean. For an absolutely continuous nonmonotone response, the finite-interval identity still holds, but $-S'$ can have signed contributions and need not define a probability distribution.

For $\alpha > 0$, substituting $t=\tau/\alpha$ gives
\begin{equation}
  \alpha\overline T_X
  = \int_0^\infty S_X(\tau/\alpha;c_X)\,d\tau.
  \label{eq:supp-scaled-mean-clock}
\end{equation}
When both integrated times are positive and finite, their ratio is unchanged by this common time rescaling. The integral includes both the early response and the tail.

\section{Continuous-time embedding and local Fokker--Planck representation}
\label{sec:supp-local-representation}

This section develops alternatives to the finite-step measure map. The additive jump system uses independent mechanism clocks; the local PDE additionally truncates displacement moments and omits a synchronous endpoint mixed derivative. These choices supplement the exposure and endpoint closures in Sec.~\ref{sec:supp-derivations}.

\subsection{Continuous-time embedding of opportunities}
\label{sec:supp-poissonization}

The measure map advances a complete synchronous opportunity every $\Delta t$. To construct an additive continuous-time alternative, give opinion opportunities a Poisson clock of rate $\nu$ and use an independent, acceptance-thinned replacement clock of rate $\nu q_{\rm s}$. At each opinion opportunity, $K^E_{\chi,a}$ moves both edge endpoints together. The two mechanisms have independent clocks, while the endpoints share an opportunity.

In a short interval $h$, one opinion opportunity has probability $\nu h + O(h^2)$ and one replacement opportunity has probability $\nu q_{\rm s}h + O(h^2)$; multiple or simultaneous opportunities have probability $O(h^2)$. A node therefore either stays at $x$ or follows its one-opportunity destination law:
\begin{equation}
  K_h(dz \mid x) = (1 - \nu h)\delta_x(dz) + \nu hK_{\chi,a}(dz \mid x) + o(h).
  \label{eq:supp-poisson-small-time-kernel}
\end{equation}
An opinion event changes the edge field by $(\mathcal T - I)E$, while the conditional mean replacement increment at the second clock is $\mathcal J_a$, including its eligibility factor. Multiplying these increments by their respective clock probabilities and dividing by $h$ gives, for bounded tests,
\begin{align}
  \frac d{dt}\langle\varphi,\rho\rangle & = \nu\int\rho(dx)\int[\varphi(z)-\varphi(x)] K_{\chi,a}(dz \mid x), \label{eq:node-jump-weak}                        \\
  \frac d{dt}\langle\psi,E\rangle       & = \nu\langle\psi,(\mathcal T - I)E\rangle + q\langle\psi,\mathcal J_a\rangle. \label{eq:supp-edge-poisson-generator}
\end{align}

\subsubsection{Signed-measure gain--loss equations}
\label{sec:supp-measure-duality}

In the node weak equation, kernel normalization rewrites the loss integral as $\langle\varphi,\rho\rangle$. The remaining gain is the push-forward by $K_{\chi,a}$. This recovers the strong node equation~\eqref{eq:node-jump-strong}; the edge terms similarly recover Eq.~\eqref{eq:edge-jump-strong}. Pairing these signed-measure equations with tests returns the weak equations, and indicator tests identify the integrated evolution on every measurable set. Time derivatives hold almost everywhere when that evolution is absolutely continuous. Densities, when they exist, represent the same measure identities. The full finite-count kernel from Eq.~\eqref{eq:finite-exposure-kernel} is retained.

The independent-clock construction separates the mechanisms. Multiplying the complete synchronous one-opportunity increment by $\nu$ instead gives the frozen-state generator
\begin{equation}
  \begin{aligned}
    \nu(E^+ - E) & = \nu(\mathcal T - I)E + q\mathcal J_a \\
                 & \quad + q(\mathcal T - I)\mathcal J_a.
  \end{aligned}
  \label{eq:supp-synchronous-embedding}
\end{equation}
The final term transports the replacement increment and equals $\nu q_{\rm s}(\mathcal T - I)\mathcal J_a$. The additive generator omits it because simultaneous events of the independent clocks have probability $O(h^2)$. Under Eq.~\eqref{eq:parameter-correspondence}, its weak size is $O(\alpha q\Delta t)$. Independent clocks therefore change the finite-step evolution while preserving its leading small-update form.

\subsubsection{Grid discretization of the additive generator}
\label{sec:supp-jump-grid}

For a fixed-grid representation, store $\rho_i=\rho(B_i)$ and $E_{ij}=E(B_i\times B_j)$. A nonnegative kernel quadrature with linear deposition gives $T_{ij}\approx K_{\chi,a}(B_j\mid x_i;Z)$, with $T\boldsymbol1=\boldsymbol1$. Set $J_{ij}=\rho_i h_{a,i}(g_{a,ij}-\ell_{ij})$. The additive generator then becomes
\begin{equation}
  \begin{aligned}
    \dot\rho & = \nu(T^T\rho - \rho),             \\
    \dot E   & = \nu(T^TET - E) + \nu q_{\rm s}J.
  \end{aligned}
  \label{eq:supp-jump-grid-generator}
\end{equation}
It preserves total masses and $\dot E\boldsymbol1 = \bar k\dot\rho$ when $E\boldsymbol1 = \bar k\rho$. For forward Euler, a sufficient positivity restriction is
\begin{equation}
  \nu\delta t(1 + q_{\rm s}) \leq 1.
  \label{eq:supp-jump-euler-positivity}
\end{equation}
The loss component is $J^-_{ij} := \rho_i h_{a,i}\ell_{ij}$. Equation~\eqref{eq:supp-measure-eligibility-bound} gives $J^-_{ij} \leq E_{ij}$, so the old mass survives both explicit losses under this restriction; all gains are nonnegative. The integration substep $\delta t$ and the physical kernel interval $\Delta t = \nu^{-1}$ are distinct.

\subsection{Weak expansion and remainder}
\label{sec:supp-hk-weak}

At a frozen state $Z$ and fixed $\chi,a$, let $\Delta^\chi_x$ have law $\sum_{u,v}\omega_{uv,a}\Lambda^\chi_{uv,a}$, including its zero atom. Pairing the node map with a smooth test function gives
\begin{equation}
  \langle\varphi,\rho^+\rangle
  = \int\mathbb E[\varphi(x + \alpha\Delta t\,\Delta^\chi_x) \mid x]\rho(dx).
  \label{eq:supp-hk-dual-map}
\end{equation}
Taylor expansion of the test at the old opinion $x$ makes the first and second terms proportional to $\Delta^\chi_x$ and $(\Delta^\chi_x)^2$. Averaging identifies $\bar\delta_a$ and $G_{\chi,a}$; division by $\Delta t$ then gives, for $\varphi \in C^3(\Omega)$,
\begin{equation}
  \begin{aligned}
    \frac{\langle\varphi,\rho^+ - \rho\rangle}{\Delta t} = {} & \alpha\int \bar\delta_a(x)\varphi'(x)\rho(dx)                      \\
                                                              & +\frac{\alpha^2\Delta t}{2}\int G_{\chi,a}(x) \varphi''(x)\rho(dx) \\
                                                              & +R_{\chi,3}[\varphi].
  \end{aligned}
  \label{eq:finite-exposure-km}
\end{equation}
Taylor's third-order remainder is bounded by the third displacement moment. For the exact closed-list law, $|\Delta^\chi_x| \leq \min\{\epsilon,2\}$, and the convex update stays in $\Omega$ when $\alpha\Delta t \leq 1$. Hence
\begin{equation}
  |R_{\chi,3}[\varphi]| \leq
  \frac{\alpha^3\Delta t^2}{6}\|\varphi'''\|_\infty
  \int\mathbb E(|\Delta^\chi_x|^3 \mid x)\rho(dx).
  \label{eq:finite-exposure-remainder}
\end{equation}
This bound applies before the HK normal representation and spatial compression. Retaining the first two terms gives the local drift and finite-step raw-second-moment coefficient. At fixed $\alpha$, the latter is $O(\Delta t)$ and vanishes in the strict small-update limit. Dividing the equation by $\alpha$ to use $\tau = \alpha t$ makes its relative coefficient proportional to $\alpha_{\rm s} = \alpha\Delta t$, as in Sec.~\ref{sec:supp-parameter-scaling}.

\subsubsection{Raw moments and the generator convention}

At a frozen state, let $K$ also denote the operator on tests, $(K\varphi)(x) = \int\varphi(z)K_{\chi,a}(dz \mid x;Z)$. The calculation above expands $(K - I)/\Delta t$, the Poisson-embedded generator. Because $G_{\chi,a} = \operatorname{Var}(\Delta_x^\chi \mid x) + \bar\delta_a^2$, its second-order coefficient includes the squared mean displacement. For a constant deterministic translation on the line, $K = \exp(\Delta t\,v\partial_x)$, this difference quotient has a quadratic term, whereas $\log K/\Delta t = v\partial_x$ does not. Thus the two-moment PDE approximates the Poisson-embedded generator; it is not an exact continuous interpolation of the finite-step measure map. Both share the leading drift as $\Delta t \to 0$.

\subsection{Local Fokker--Planck equations}
\label{sec:drift-density}

For density states, retaining the first two displacement moments gives the node drift and diffusion coefficients. To allow an extension beyond the main model, define $D_0\geq0$ as the coefficient of independent background diffusion; the reported comparisons set it to zero:
\begin{equation}
  \begin{aligned}
    v_a        & = \nu\alpha_{\rm s}\bar\delta_a = \alpha\bar\delta_a,                                         \\
    D_{\chi,a} & = D_0 + \frac{\nu\alpha_{\rm s}^2}{2}G_{\chi,a} = D_0 + \frac{\alpha^2\Delta t}{2}G_{\chi,a}.
  \end{aligned}
  \label{eq:implemented-drift-diffusion}
\end{equation}
The finite-list law supplies the second term in $D_{\chi,a}$, which remains when independent background diffusion is absent. In the weak equation these coefficients multiply $\varphi'$ and $\varphi''$. Matching these weak terms in the interior of the opinion domain gives
\begin{equation}
  \partial_t\rho = -\partial_x(v_a\rho)
  + \partial_{xx}(D_{\chi,a}\rho).
  \label{eq:rho-pde}
\end{equation}
\subsubsection{Synchronous endpoint mixed term}
\label{sec:supp-endpoint-expansion}

Both endpoints move in the same opinion opportunity. For their increments $h_x = \alpha_{\rm s}\Delta_x^\chi$ and $h_y = \alpha_{\rm s}\Delta_y^\chi$, the product kernel gives
\begin{equation}
  \begin{aligned}
    \mathbb E[h_xh_y \mid x,y,Z] & = \mathbb E[h_x \mid x,Z]\mathbb E[h_y \mid y,Z]  \\
                                 & = \alpha_{\rm s}^2\bar\delta_a(x)\bar\delta_a(y).
  \end{aligned}
  \label{eq:supp-endpoint-cross-moment}
\end{equation}
Thus zero endpoint covariance does not remove the cross raw moment. The two-variable Taylor expansion contains $h_xh_y\partial_{xy}\psi$; multiplication by the opinion-event rate $\nu$ and transfer of the derivatives to $E$ gives
\begin{equation}
  \nu\alpha_{\rm s}^2
  \partial_{xy}[\bar\delta_a(x)\bar\delta_a(y)E].
  \label{eq:synchronous-edge-mixed-coefficient}
\end{equation}
The implemented local edge representation omits this mixed derivative and uses
\begin{equation}
  \begin{aligned}
    \left. \partial_tE \right|_{\rm op} = {} & -\partial_x[v_a(x)E] - \partial_y[v_a(y)E]                      \\
                                             & +\partial_{xx}[D_{\chi,a}(x)E] + \partial_{yy}[D_{\chi,a}(y)E],
  \end{aligned}
  \label{eq:edge-op-pde}
\end{equation}
with the complete equation
\begin{equation}
  \partial_tE = \left. \partial_tE \right|_{\rm op} + \mathcal R_a.
  \label{eq:edge-pde}
\end{equation}
We impose no-flux boundaries on the node equation and both edge coordinates to conserve mass in the local model. The finite-step kernel instead enforces the bounded opinion domain through its destination support. The omitted mixed term and retained finite-step diagonal terms are all $O(\Delta t)$ at fixed $\alpha$; keeping only the latter is an additional diagonal approximation. The local path also inherits the independent-clock choice in Sec.~\ref{sec:supp-poissonization}, which omits the motion--replacement term in Eq.~\eqref{eq:supp-synchronous-embedding}. In the strict limit $\Delta t \to 0$ with fixed $\alpha,q,D_0$, these finite-step corrections vanish; HK and Deffuant share the leading drift and the same background diffusion. A correlated endpoint kernel replaces the product cross moment by its conditional cross raw moment, with the same generator order for bounded $O(\Delta t)$ increments.

\subsection{Energy budgets of the local representation}
\label{sec:energy-budgets}
\label{sec:supp-energy-channel-budgets}

For sufficiently regular densities, write
\begin{equation}
  \begin{aligned}
    J_\rho & = v_a\rho - \partial_x(D_{\chi,a}\rho), \\
    J_x    & = v_a(x)E - \partial_x[D_{\chi,a}(x)E], \\
    J_y    & = v_a(y)E - \partial_y[D_{\chi,a}(y)E].
  \end{aligned}
  \label{eq:energy-probability-currents}
\end{equation}
Multiply the node continuity equation by the variational derivative $\Phi_\rho$, and the edge continuity equation by $W_\epsilon/\bar k$. No-flux boundaries remove boundary terms on integration by parts. Since $\partial_xW_\epsilon(x - y) = W_\epsilon'(x - y)$ and $\partial_yW_\epsilon(x - y) = -W_\epsilon'(x - y)$, the two endpoint currents enter with opposite signs:
\begin{equation}
  \begin{aligned}
    \dot{\mathcal U}_\rho & = \int\partial_x\Phi_\rho\,J_\rho\,dx,                      \\
    \dot{\mathcal U}_E    & = \frac1{\bar k}\iint W_\epsilon'(x - y)(J_x - J_y)\,dx\,dy \\
                          & \quad - q R_{E,a}(Z),
  \end{aligned}
  \label{eq:energy-current-budgets}
\end{equation}
Here $W_\epsilon'(s) = \mathcal E_\star s\boldsymbol1_{\{|s|<\epsilon\}}$ almost everywhere, and $R_{E,a} \geq 0$ is defined in Eq.~\eqref{eq:supp-rewiring-energy-budget}.

Substituting $v_a$ and $D_{\chi,a}$ gives
\begin{equation}
  \begin{aligned}
    \dot{\mathcal U}_\rho & = \alpha A_{\rho,a} + D_0B_\rho + \frac{\alpha^2\Delta t}{2}C_{\rho,\chi,a},   \\
    \dot{\mathcal U}_E    & = \alpha A_{E,a} + D_0B_E + \frac{\alpha^2\Delta t}{2}C_{E,\chi,a} - qR_{E,a}.
  \end{aligned}
  \label{eq:energy-parameter-budgets}
\end{equation}
With $K_\epsilon(s) = W_\epsilon'(s)$ almost everywhere, the coefficients are
\begin{align}
  A_{\rho,a}      & = \int\rho\bar\delta_a\partial_x\Phi_\rho\,dx,\notag                                                \\
  B_\rho          & = -\int\partial_x\Phi_\rho\partial_x\rho\,dx,\notag                                                 \\
  C_{\rho,\chi,a} & = -\int\partial_x\Phi_\rho \partial_x(G_{\chi,a}\rho)\,dx, \label{eq:supp-node-energy-coefficients} \\
  A_{E,a}         & = \frac1{\bar k}\iint K_\epsilon(x - y)E(x,y) [\bar\delta_a(x) - \bar\delta_a(y)]\,dx\,dy,\notag    \\
  B_E             & = \frac1{\bar k}\iint K_\epsilon(x - y) [-\partial_x E + \partial_y E]\,dx\,dy,\notag               \\
  C_{E,\chi,a}    & = \frac1{\bar k}\iint K_\epsilon(x - y)\big\{ -\partial_x[G_{\chi,a}(x)E]\notag                     \\
                  & \hspace{9em} + \partial_y[G_{\chi,a}(y)E] \big\}\,dx\,dy. \label{eq:supp-edge-energy-coefficients}
\end{align}
In the general adaptive model, $R_{E,a}$ is nonnegative; the other contributions, including background diffusion, can have either sign. The current form uses first derivatives, accommodating the nonsmooth potential at $|x - y| = \epsilon$. The coefficients depend on the frozen state and exposure law. Their dependence on $\alpha$, $q$, or $D_0$ enters through the trajectories.

If a restricted reciprocal model satisfies $\bar\delta_a = -M(x)\partial_x\Phi_\rho$ with $M \geq 0$ and diffusion absent, then $\dot{\mathcal U}_\rho = -\alpha\int\rho M |\partial_x\Phi_\rho|^2dx \leq 0$. Directed finite-list exposure does not in general satisfy that sufficient gradient-alignment condition.

These identities describe the diagonal local PDE. Section~\ref{sec:supp-energy-measure-increments} gives the finite-step measure map's budgets for nonsmooth $W_\epsilon$.

\subsection{Finite-volume computation and background diffusion}
\label{sec:supp-discrete-2m}

On a uniform grid of cell width $\Delta x$, let $\bar\rho_i = \rho_i/\Delta x$ be the cell-centered density. The interior-face flux is
\begin{equation}
  J_{i+1/2} = v_{i+1/2}^+\bar\rho_i +
  v_{i+1/2}^-\bar\rho_{i+1}
  - \frac{D_{i+1}\bar\rho_{i+1} - D_i\bar\rho_i}{\Delta x},
  \label{eq:supp-finite-volume-flux}
\end{equation}
where $v_{i+1/2} = (v_i + v_{i+1})/2$, $v^+ = \max(v,0)$, $v^- = \min(v,0)$, and boundary fluxes are zero. Here $n$ indexes numerical substeps of length $\delta t$. Define $(L_n\rho)_i = J_{i-1/2} - J_{i+1/2}$ with coefficients frozen at $Z_n$. The common backward-Euler node and endpoint update is
\begin{equation}
  \begin{aligned}
    \rho_{n+1} & = (I - \delta t L_n)^{-1}\rho_n,                               \\
    E_{n+1}    & = (I - \delta t L_n)^{-1} E_n^{\rm rw}(I - \delta t L_n)^{-T},
  \end{aligned}
  \label{eq:supp-fp-step}
\end{equation}
where $E_n^{\rm rw} = E_n + \delta t\mathcal R_{a,n}$. The coefficients contain the physical $\Delta t$ in Eq.~\eqref{eq:implemented-drift-diffusion}, while $\delta t$ integrates the local PDE. Left and right multiplication transport both edge coordinates with the frozen node operator, introducing a Lie-splitting error.

For frozen coefficients, $L_n$ has nonnegative off-diagonal entries and zero column sums, so its backward-Euler resolvent is nonnegative and column stochastic. The common node and endpoint operator preserves masses and the source-row constraint; the separate explicit source still requires $q\delta t \leq 1$. Upwind transport adds leading spatial diffusion approximately $|v|\Delta x/2$ for constant smooth drift, which can mask the modeled $\alpha^2\Delta t G_{\chi,a}/2$ at small updates.

Comparisons with the measure map include the Taylor remainder in Eq.~\eqref{eq:finite-exposure-remainder}, the omitted edge mixed coefficient, HK normal representation and compression, and finite-volume flux and splitting errors. At large $\alpha\Delta t$, matching drift and second raw moment can lose multimodal destination laws and alter basin selection.

The \texttt{fokker\_planck} implementation evaluates Eq.~\eqref{eq:implemented-drift-diffusion} from the finite-list mixture; local-path comparisons use $\delta t = \Delta t$. For $D_0 > 0$, fixed-grid \texttt{measure} can follow transport with a backward-Euler no-flux diffusion step. A common nonnegative column-stochastic resolvent for nodes and both edge coordinates preserves masses and source rows. The \texttt{measure\_moving} implementation excludes independent background diffusion.

\section{Simulation designs, estimators, and numerical checks}
\label{sec:supp-estimation-diagnostics}

This section collects the comparison designs, observables, uncertainty estimates, and numerical checks. The additional scientific comparisons are reported in Sec.~\ref{sec:supp-completed-evidence}.

\subsection{Computational designs and matched initial conditions}
\label{sec:supp-computational-design}

Unless varied explicitly, the comparisons use $k_{\rm N}=15$, $k_{\rm R}=10$, $\alpha=0.02$, $\Delta t=1$, $\tau_{\rm R}=\epsilon$, and 33-point HK quadrature; the reference measure resolution is $B=241$. Confidence radii are $\epsilon=0.2,0.4,0.8$, and recommendation exponents are $\zeta=1,4$. Histories, reposting, and independent background diffusion are absent. Table~\ref{tab:supp-comparison-designs} specifies the varied conditions, representations, initialization, replication, and observation windows. The fixed-grid and moving-support schemes are described in Sec.~\ref{sec:supp-numerical-implementation}.

\begin{table*}[t]
  \centering
  \small
  \caption{Comparison designs. Each design includes both HK and Deffuant unless stated otherwise. The five recommendation rules are Random, Opinion1, Opinion4, Structure1, and Structure4. Each microscopic prediction starts from the empirical node and edge measures of its corresponding full initial state. Windows are in scaled time $\tau=\alpha t$; pairwise $D_X$ windows follow the endpoint convention in Sec.~\ref{sec:supp-mean-release}.}
  \label{tab:supp-comparison-designs}
  \begin{tabular}{@{}p{0.18\textwidth}p{0.27\textwidth}p{0.27\textwidth}p{0.18\textwidth}@{}}
  \toprule
  Design & Varied conditions & Initialization and replication & Observed window \\
  \midrule
  Recommendation scan & All five recommendation rules; relative rate $r$ & Measure map; uniform node measure; random mixing & Own observed horizon, up to $480$ \\
  Decreasing updates & All five recommendation rules; $r=0.25,2,10$; $\alpha=0.0025,0.005,0.01,0.02,0.04,0.08$; $q=r\alpha$ & Measure map; same uniform random-mixing state & Pairwise $D_X$ window \\
  Numerical controls & Opinion4/Structure4; $r=2$; $B=81,161,321$, $Q=9$, or $\Delta t=0.5$ & Measure map; uniform random mixing; one control varied from defaults & Pairwise $D_X$ window \\
  Matched microscopic responses & Random, Opinion4, Structure4; $N=500$; $r=2$; fixed-grid and moving-support predictions & Two initial states; eight processes per state and configuration; shared empirical initialization & All records through $\tau=480$ \\
  Population ensembles & Random, Opinion4, Structure4; $N=250,500,1000,2000,4000$; $\epsilon=0.4$; $r=2$; microscopic only & Four initial states; four processes per state; $B=161$ excess-concordance observation grid & Own terminal window, at most $\tau=400$ \\
  Fixed-ensemble grid audit & HK Random; $N=500$; $r=10$; $B=81,161,241$ & Fixed-grid measure map; same four physical initial states and 16 processes per state across prediction grids & $\tau\leq30$ \\
  \bottomrule
\end{tabular}
\end{table*}

The recommendation scan uses $r\in\{0,0.125,0.25,0.5,1,2,4,8,10,16,32\}$ with $q=r\alpha$.

The microscopic population-size experiment in Fig.~\ref{fig:population-robustness} uses Random, Opinion4, and Structure4 at $N=250,500,1000,2000,4000$, with $\epsilon=0.4$ and $r=2$. Its 30 configurations contain 120 configuration--initial-state groups and 480 processes. Each process stops after 61 consecutive completed rounds with no successful rewiring and maximum opinion change below $10^{-7}$, or after 20,000 rounds. In the completed cohort, 467 processes meet the stopping rule and 13 reach the cap. With $\alpha=0.02$, their observed horizons range from $T_{gb}=16.08$ to 400 in scaled time. Energy and continuous-variance records are saved every five rounds, with additional initial, first-round, and actual terminal observations. Node and joint-edge fields are saved at $\tau=0,0.02,4,24,30,120,240,400$ when reached, and at the actual terminal time. Initial opinions are uniform samples on $[-1,1]$, with directed fixed-out-degree random-mixing graphs. Initial-state indices identify different states across $N$, so size comparisons are unpaired. Reusing an initial state across rules or recommenders preserves the replication unit. Section~\ref{sec:supp-conditional-ensembles} specifies how the trajectory-specific endpoints enter the structure and relaxation-time summaries.

\subsection{Observables and finite-window reference estimation}
\label{sec:supp-mean-release}
\label{sec:supp-population-protocol}

The integrated energy-relaxation time is defined in Eq.~\eqref{eq:energy-survival-normalization}; its release-weighted identity and time rescaling are derived in Sec.~\ref{sec:supp-integrated-time}. For saved times $t_j$ through $T=t_m$ and a specified reference $c_X^{\rm ref}$, trapezoidal integration gives the finite-window estimate
\begin{equation}
  \begin{aligned}
    \widehat T_X^{[0,T]}(c_X^{\rm ref}) &= \sum_{j=0}^{m-1}\frac{t_{j+1}-t_j}{2} \\
    &\quad\times\big[S_X(t_j;c_X^{\rm ref})+S_X(t_{j+1};c_X^{\rm ref})\big].
  \end{aligned}
  \label{eq:supp-mean-trapezoid}
\end{equation}
Multiplication by $\alpha$ yields the scaled relaxation-time estimate $\widehat\Theta_X$. Each reported estimate uses its curve's terminal-median energy as reference and its observed horizon; the nominal final-10\% estimator and its short-record sample-count guard are specified for the population experiment in Sec.~\ref{sec:supp-conditional-ensembles}. Matched relaxation-time comparisons use a common window. We use the signed residuals without clipping or fitted tail continuation.

Full-energy trajectory discrepancies use the scaled-time curves $u_X(\tau)=\mathcal U_X(\tau/\alpha)$, with each run's own $\alpha$, and
\begin{equation}
  D_X=\frac{1}{T\,u_{X,\mathrm{ref}}(0)}
  \int_0^T\left|u_X(\tau)-u_{X,\mathrm{ref}}(\tau)\right|\,d\tau.
  \label{eq:supp-normalized-energy-gap}
\end{equation}
The reference is the smallest-update curve in the physical-update test, the default measure-map curve in the numerical controls of Table~\ref{tab:supp-comparison-designs}, and the conditional microscopic mean in Fig.~\ref{fig:supp-response-factors}(c,d). No terminal plateau is subtracted. Each pair uses the later recorded endpoint $T$, holding the shorter curve at its last value; this extension approximates an unobserved tail. Integration is piecewise linear on the union of saved grids, including zero crossings of the difference. We report $100D_X$ as a percentage, requiring $u_{X,\mathrm{ref}}(0)>0$.

The endpoint reference affects the relaxation-time estimate over the full window. With the asymptotic reference $c_X$ and a nonnegative residual beyond $T$, the exact finite-window integral is a lower bound on $\overline T_X$; an empirical reference does not guarantee this bound. Section~\ref{sec:supp-area-results} compares raw energies and relaxation times to distinguish endpoint differences from response persistence.

Opinion variance uses continuous microscopic opinions. Excess concordance applies the confidence indicator to the $B=161$ edge-bin centers and subtracts the independent-pairing reference formed from that histogram's actual source and target marginals. It approximates the measure-level diagnostic of Eq.~\eqref{eq:collective-edge-concordance}. Near consensus means continuous opinion variance below $10^{-8}$. Scalar ensemble summaries average the observable across realizations; for opinion variance, excess concordance, and node energy, this generally differs from evaluating it on the mean measure. Edge energy is linear in $E$ at fixed degree.

The fixed-ensemble grid audit reports the one-dimensional Wasserstein distance $W_1$ between node distributions in opinion units.

\subsection{Replication variance and uncertainty}
\label{sec:supp-conditional-ensembles}

Matched energy comparisons average all eight complete process energy trajectories within an initial state before calculating the normalized response and relaxation time. This differs from averaging relaxation times calculated from individually normalized process curves because their plateaus and amplitudes can differ. When repetitions approach different collective outcomes, the mean curve combines their frequencies and energy histories. Conditional 95\% intervals use 1000 whole-process bootstrap resamples. For relaxation times, each resample recalculates the mean curve, its own endpoint reference, and the time estimate; raw-energy bands are pointwise. The same microscopic mean and relaxation-time interval appear once alongside the fixed-grid and moving-support predictions. Terminal-peak counts do not select processes. Figure~\ref{fig:supp-response-factors}(a,b) reports relaxation-time factor point estimates; panels (c,d) instead calculate $D_X$ from each resampled mean curve, without endpoint subtraction. Matched process-seed blocks are preserved for recommendation contrasts. Intervals condition on the initial state and exclude variation across initial states and systematic closure, reference, or tail uncertainty.

Population summaries use $G=4$ independent initial states and $R=4$ processes per state. For each process, we calculate the scalar observable, relaxation time, or log relaxation-time ratio before averaging:
\begin{equation}
  \begin{aligned}
    \bar Y_g&=\frac14\sum_bY_{gb},\qquad
    \bar Y=\frac14\sum_g\bar Y_g,\\
    \operatorname{SE}(\bar Y)&=\sqrt{\frac1{12}\sum_g(\bar Y_g-\bar Y)^2}.
  \end{aligned}
  \label{eq:population-standard-error}
\end{equation}
Bars in Fig.~\ref{fig:population-robustness} show one standard error. Opinion variance and excess concordance are evaluated at each process's actual terminal time $T_{gb}$. Each relaxation time is estimated over that process's complete observed interval $[0,T_{gb}]$, without extending an early-stopped trajectory. The endpoint reference is the median of its final $n_{\rm tail}$ saved energies, with the sample-count guard
\begin{equation}
  n_{\rm tail}=\min\!\left\{n,501,\max\!\left(51,\left\lfloor\frac n{10}\right\rfloor\right),\max\!\left(1,\left\lfloor\frac n5\right\rfloor\right)\right\},
\end{equation}
for $n$ saved points. Thus the nominal final-10\% reference can use a larger fraction of a short trace. Direct integration on the saved $\tau$ grid gives $\widehat\Theta_X$, with no additional factor of $\alpha$. We compute $\log(\widehat\Theta_E/\widehat\Theta_\rho)$ for each process before averaging. All processes are included, so the summaries describe the terminal states and energy responses under the stopping protocol, including variation in stopping times.

\subsection{Physical-update and numerical sensitivity}
\label{sec:supp-scaling-protocol}

The decreasing-update comparisons test the reduction in Sec.~\ref{sec:supp-parameter-scaling}; spatial and quadrature controls examine the numerical representation separately.

\subsubsection{Decreasing physical updates}

We use the decreasing-update design in Table~\ref{tab:supp-comparison-designs}. The comparisons below refer to the Opinion4/$r=2$ subset shown in main-text Fig.~\ref{fig:rate-scaling}.

Raw $\mathcal U_\rho$ and $\mathcal U_E$ are plotted against $\tau$ before normalization, without fitted time alignment or plateaus. At fixed $r$, each larger $\alpha$ is compared with $\alpha_{\rm ref}=0.0025$ using $D_X$ [Sec.~\ref{sec:supp-mean-release}, Eq.~\eqref{eq:supp-normalized-energy-gap}]. Measure-map runs may stop after joint state--energy stationarity. Pairwise comparison horizons in the displayed subset range from $\tau=159.8$ to 332.4.

For $\alpha=0.005$, the largest discrepancy across both rules and energy channels is 0.238\%, 0.363\%, and 0.00555\% at $\epsilon=0.2,0.4,0.8$, respectively. The finest updates therefore give similar energy histories in this displayed configuration. The dependence on update size is nonmonotone: at $\epsilon=0.4$, these maxima are 37.40\%, 38.46\%, 6.51\%, and 34.26\% for $\alpha=0.01,0.02,0.04,0.08$.

\subsubsection{Spatial resolution and quadrature}

\begin{figure*}[tp]
  \centering
  \includegraphics[width=\textwidth]{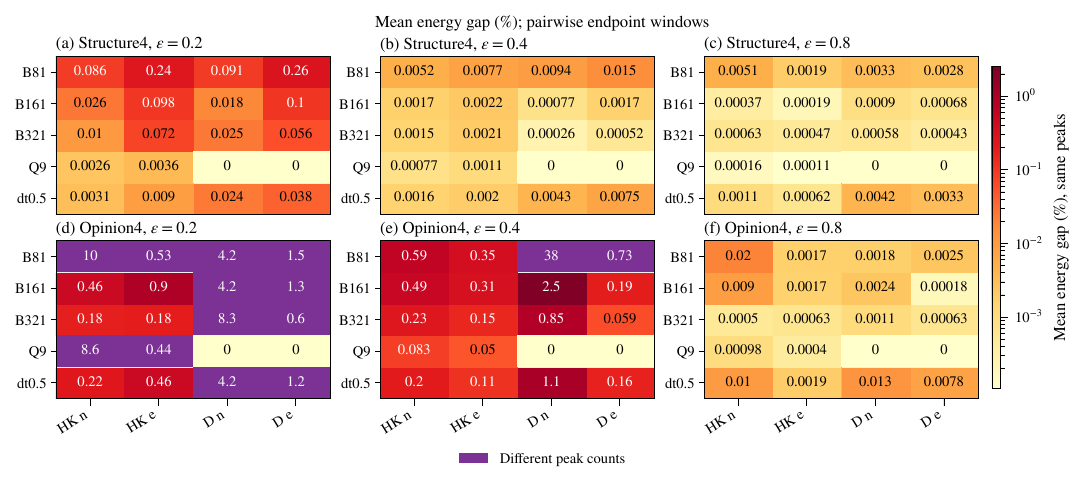}
  \caption{Full-energy discrepancies for the measure-map numerical controls in Table~\ref{tab:supp-comparison-designs}. Panel rows are Structure4 and Opinion4; columns use $\epsilon=0.2,0.4,0.8$. Within each panel, columns show HK node/edge and Deffuant node/edge energies. B81/B161/B321 change spatial resolution, Q9 changes HK quadrature, and dt0.5 changes the physical update interval. Numbers are $100D_X$ from Eq.~\eqref{eq:supp-normalized-energy-gap}. Equal-peak comparisons use the numerical color scale; different-peak comparisons use fixed purple independently of magnitude. Peak counts use actual recorded endpoints. HK/D denote the two update rules and n/e the energy channels.}
  \label{fig:supp-current-numerics}
\end{figure*}

Figure~\ref{fig:supp-current-numerics} reports the numerical controls specified in Table~\ref{tab:supp-comparison-designs}. Among comparisons with equal recorded terminal-peak counts, the largest $100D_X$ is 0.904\%, 2.506\%, and 0.01996\% at $\epsilon=0.2,0.4,0.8$, respectively. Different-peak comparisons occur at the first two radii, reaching 10.150\% and 38.221\%. The larger discrepancies can therefore accompany changes in terminal organization. Nine-point quadrature gives exactly zero Deffuant differences because that rule uses an unchanged exact atomic partner calculation. Varying physical $\Delta t$ changes the measure map, whereas numerical substeps integrate a fixed local PDE.

\subsubsection{Grid-sensitive and persistent prediction errors}
\label{sec:supp-distribution-failures}

The separate fixed-grid audit in Table~\ref{tab:supp-comparison-designs} holds the microscopic ensemble fixed across prediction grids. Each conditional fixed-grid prediction projects the same continuous initial opinions and graph onto its grid.

At $\tau=30$, microscopic node histograms and measure-map predictions are conservatively projected to a common 81-bin grid. The reported $W_1$ is the distance between the conditional mean microscopic distribution and its prediction on this grid's bin centers. Whole-process bootstrap intervals condition on the initial state, using 1000 resamples. The comparison measures sensitivity to the prediction grid while holding the microscopic reference fixed.

Table~\ref{tab:supp-fixed-ensemble-grid} gives the point estimates for every initial state. Grid sensitivity varies across initial states: at $\epsilon=0.4$, initial state 1 improves from $W_1=0.328$ at $B=81$ to 0.00733 at $B=241$, whereas initial state 3 retains a distance of 0.0923 at the finest grid. Refinement does not improve every comparison monotonically; at $\epsilon=0.8$, initial state 0 has a larger distance at $B=241$ than at either coarser grid. These fixed-ensemble comparisons distinguish sensitivity to the prediction grid from discrepancies remaining at the finest tested resolution.

\begin{table}[tb]
  \centering
  \small
  \setlength{\tabcolsep}{4pt}
  \caption{Conditional-mean node-distribution prediction distance for the separate fixed-grid audit at $\tau=30$, with HK Random, $r=10$, and $N=500$. Each row reuses the same 16 microscopic processes across the three prediction grids. All distributions are conservatively projected to the common 81-bin observation grid before computing $W_1$.}
  \label{tab:supp-fixed-ensemble-grid}
  \begin{tabular}{@{}ccrrr@{}}
    \toprule
    $\epsilon$ & Initial & $B=81$ & $B=161$ & $B=241$ \\
    \midrule
    0.2 & 0 & $0.0103$ & $0.01605$ & $0.01337$ \\
    0.2 & 1 & $0.04465$ & $0.04399$ & $0.04241$ \\
    0.2 & 2 & $0.0865$ & $0.06546$ & $0.0121$ \\
    0.2 & 3 & $0.06432$ & $0.04395$ & $0.03583$ \\
    \addlinespace
    0.4 & 0 & $0.01217$ & $0.01237$ & $0.008832$ \\
    0.4 & 1 & $0.3284$ & $0.008953$ & $0.007335$ \\
    0.4 & 2 & $0.01308$ & $0.01016$ & $0.01025$ \\
    0.4 & 3 & $0.09651$ & $0.09368$ & $0.09231$ \\
    \addlinespace
    0.8 & 0 & $0.002118$ & $0.00147$ & $0.005602$ \\
    0.8 & 1 & $0.00361$ & $0.003265$ & $0.00139$ \\
    0.8 & 2 & $0.001804$ & $0.0009833$ & $3.608\times10^{-5}$ \\
    0.8 & 3 & $0.002023$ & $0.0009326$ & $4.768\times10^{-6}$ \\
    \bottomrule
  \end{tabular}
\end{table}

\subsection{Finite-step energy budgets}
\label{sec:supp-channel-diagnostics}
\label{sec:supp-channel-landscapes}

With confidence and energy evaluated at actual support positions, frozen-opinion replacement dissipates edge energy; endpoint transport can oppose this loss. We compare moving-support and fixed-grid representations of the measure map with $B=241$, $\epsilon=0.2,0.4,0.8$, $\alpha=0.02$, $\Delta t=1$, $(k_{\rm N},k_{\rm R})=(15,10)$, and 33-point HK quadrature. Opinion-based recommendations use $\tau_{\rm R}=\epsilon$; background diffusion is absent. Each representation runs 90 uniform/random-mixing paths crossing both update rules, five recommendation rules, and $r=0.25,2,10$. All 1500 opportunities through $\tau=30$ are recorded.

For the rewired field $E_n^{\rm rw}=E_n+q\Delta t\,\mathcal J_a[Z_n]$, define
\begin{align}
  R_n & = \mathcal U_E[E_n^{\rm rw}]-\mathcal U_E[E_n],\notag\\
  M_n & = \mathcal U_E[E_{n+1}]-\mathcal U_E[E_n^{\rm rw}],\notag\\
  \mathcal U_E[E_m]-\mathcal U_E[E_0] & = \sum_{n<m}(R_n+M_n).
  \label{eq:results-finite-energy-budget}
\end{align}
Here $M_n$ includes endpoint transport and, for moving supports, compression. It retains the finite-step coupling in Sec.~\ref{sec:supp-energy-measure-increments}. Across 135000 opportunities per representation, no $R_n$ exceeds $\eta=10^{-12}\mathcal E_\star$. Prefix budget residuals remain below $10^{-15}\mathcal E_\star$. Over the same window, $|\sum_i\rho_i-1|<10^{-13}$ and $\max_i|\sum_jE_{ij}-k_{\rm N}\rho_i|<10^{-12}$.

At $\tau=30$, the cumulative post-replacement contribution $\sum_n M_n$ is positive in 6/90 fixed-grid paths and 2/90 moving-support paths. Counting positivity at any recorded prefix gives 8/90 and 3/90, respectively.

\begin{figure*}[!tbp]
  \centering
  \includegraphics[width=\textwidth]{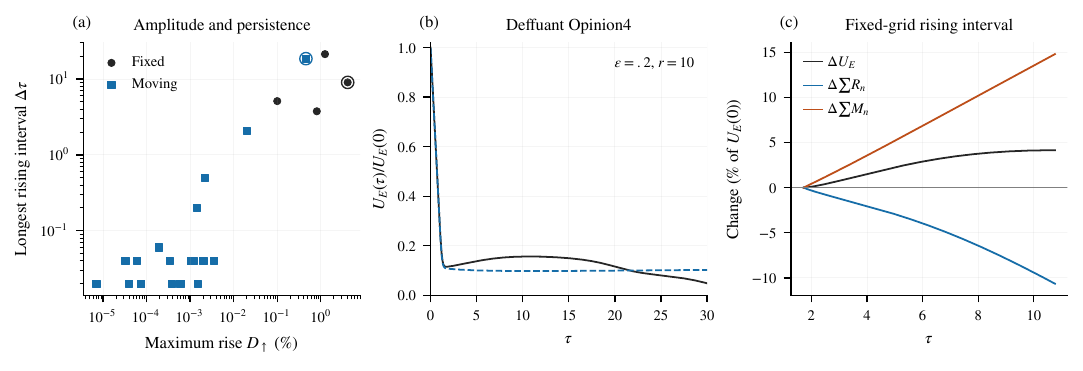}
  \caption{Edge-energy recovery. (a) Maximum relative rise and longest rising interval for paths with an increment above $\eta$; rings mark the example in (b). (b) Deffuant Opinion4, $\epsilon=0.2$, $r=10$; each path uses its initial edge energy. (c) Fixed-grid budget changes from $\tau=1.72$ over its maximum-recovery interval, divided by the fixed-grid initial edge energy.}
  \label{fig:supp-channel-budgets}
\end{figure*}

Total edge energy nevertheless increases in 4/90 fixed-grid and 22/90 moving-support paths. Rising intervals comprise consecutive increments above $\eta$. All four fixed-grid cases use Opinion4, $\epsilon=0.2$, and HK or Deffuant with $r=2$ or 10; each has one rising interval lasting $3.76$--$21.32$ scaled-time units. In 18 moving-support cases, every rising interval lasts at most three opportunities ($\Delta\tau=0.06$). The largest relative recovery, $D_\uparrow=\max_n\{\mathcal U_E[E_n]-\min_{j\leq n}\mathcal U_E[E_j]\}/\mathcal U_E[E_0]$, reaches 4.14\% and 0.456\%, respectively (Fig.~\ref{fig:supp-channel-budgets}a). Thus the higher incidence under moving supports comes mainly from brief excursions, while the fixed-grid increases concentrate in sustained recovery.

For fixed-grid Deffuant Opinion4 at $\epsilon=0.2$, $r=10$, the recovery interval $\tau=1.72$--10.76 accumulates $\sum R_n=-1.855\times10^{-3}\mathcal E_\star$ and $\sum M_n=2.577\times10^{-3}\mathcal E_\star$ (Fig.~\ref{fig:supp-channel-budgets}b,c). Endpoint transport outweighs replacement loss, raising edge energy by 4.14\% of its initial value.

\section{Supplementary results}
\label{sec:supp-completed-evidence}

\subsection{Node and edge energy relaxation respond differently to personalization}
\label{sec:supp-area-results}

\begin{figure*}[tp]
  \centering
  \includegraphics[width=\textwidth]{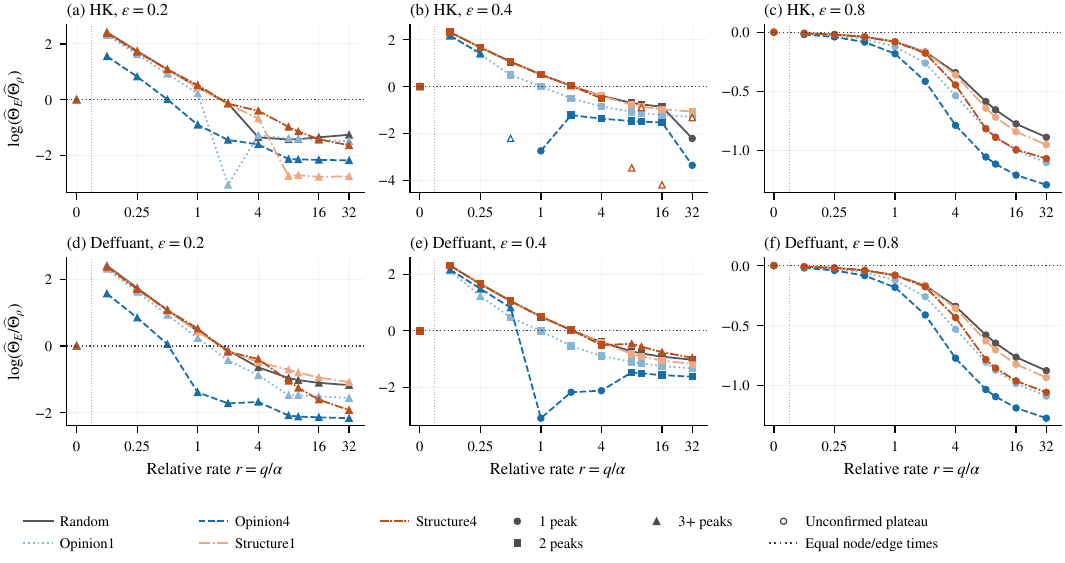}
  \caption{Ratios of integrated energy-relaxation times across recommendation rates for the measure map at $B=241$, with $\alpha=0.02$ and $\tau_{\rm R}=\epsilon$. Rows are HK and Deffuant; columns use $\epsilon=0.2,0.4,0.8$. Curves show $\Delta_a$ from Eq.~\eqref{eq:energy-area-log-ratio}; each estimate uses its own final-10\% median reference and observed horizon. Circles, squares, and triangles denote one, two, and at least three recorded terminal peaks. Hollow markers denote an unconfirmed node or edge plateau, with adjacent segments omitted. Zero marks equal node and edge relaxation times; Random is the recommendation baseline. Peak counts describe recorded distributions. The $q=0$ boundary is shown separately.}
  \label{fig:supp-recommendation-confidence}
\end{figure*}

Figure~\ref{fig:supp-recommendation-confidence} extends the recommendation-rate comparison in main-text Fig.~\ref{fig:mean-recommendation-clocks} across $\epsilon=0.2,0.4,0.8$. Both opinion-based recommendation rules give smaller edge-to-node relaxation-time ratios than Random throughout the positive-rate scan under Deffuant, and under both rules at $\epsilon=0.8$. HK Opinion1 reverses this ordering at $r=4,8,10$ for $\epsilon=0.2$ and at $r=32$ for $\epsilon=0.4$. A lower ratio means a larger node relaxation-time factor relative to Random than the corresponding edge factor; the HK reversals show where this ordering fails.

\begin{figure*}[tp]
  \centering
  \includegraphics[width=\textwidth]{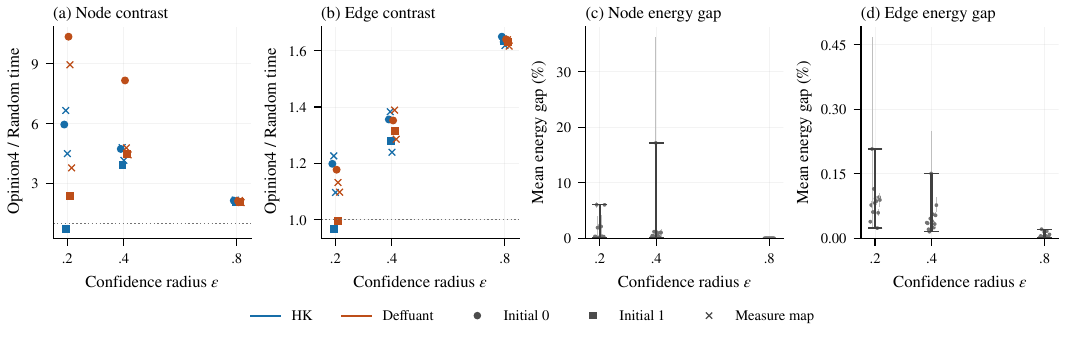}
  \caption{Recommendation response contrast and full-energy prediction discrepancies at $N=500$, $r=2$, with measure-map predictions at $B=241$ and $\tau_{\rm R}=\epsilon$. (a,b) Node and edge integrated energy-relaxation time factors, $\widehat\Theta_{X,\mathrm{Opinion4}}/\widehat\Theta_{X,\mathrm{Random}}$. Colors denote HK/Deffuant, circles/squares identify initial states, and crosses show predictions. The line at one marks no contrast. (c,d) Node and edge $100D_X$ from Eq.~\eqref{eq:supp-normalized-energy-gap}, relative to the conditional microscopic mean of all eight processes. Gray points show the 12 combinations of update rule, recommendation, and initial state per radius; thin bars are conditional 95\% whole-process mean-curve bootstrap intervals. Dark capped ranges span configuration point estimates. Factors in (a,b) have no ratio intervals. Relaxation times are estimated using each curve's own endpoint reference; (c,d) compare raw energies. All matched records reach $\tau=480$.}
  \label{fig:supp-response-factors}
\end{figure*}

The matched microscopic comparisons show that the relaxation-time contrast also depends on confidence and initial state (Fig.~\ref{fig:supp-response-factors}a,b). At $\epsilon=0.2$, Opinion4/Random node relaxation-time factors span 0.727--10.359 and edge factors 0.968--1.199; for HK initial state 1, the node and edge factors are 0.727 and 0.968. Thus the increase in node relaxation time found at $\epsilon=0.4$ is not shared by every low-confidence initial state. At $\epsilon=0.8$, node factors span 2.046--2.139 and edge factors 1.632--1.650, so both relaxation times increase, with a larger proportional change for nodes.

Figure~\ref{fig:supp-response-factors}(c,d) compares measure-map predictions with the same all-eight-process microscopic means using $D_X$, separately from the relaxation-time estimates. Across the 12 configurations, node discrepancies span 0.0490--6.039\%, 0.0899--17.175\%, and 0.00206--0.02613\% at $\epsilon=0.2,0.4,0.8$, respectively; edge ranges are 0.0238--0.2075\%, 0.0155--0.1505\%, and 0.00137--0.02119\%. All records reach $\tau=480$.

The largest node discrepancies occur at the two smaller confidence radii, whereas both channels agree more closely at $\epsilon=0.8$.

\end{refsection}

\end{document}